\documentclass[manuscript, nonacm]{acmart}
\usepackage{enumitem}
\usepackage{multirow}
\AtBeginDocument{%
  }

\setcopyright{acmlicensed}
\copyrightyear{2026}
\acmYear{2026}
\acmDOI{XXXXXXX.XXXXXXX}
\acmConference[Conference acronym 'XX]{Make sure to enter the correct
  conference title from your rights confirmation email}{June 03--05,
  2018}{Woodstock, NY}
\acmISBN{978-1-4503-XXXX-X/2018/06}

\begin{document}

\title[Pressured to Accept: Decision Friction \& Deceptive Patterns]{Pressured to Accept: Decision Friction \& Deceptive Patterns in Ride-Sharing Interfaces}

\author{Samin Ahsan}
\authornote{Both authors contributed equally to this research.}
\email{samin.ahsan@g.bracu.ac.bd}
\orcid{0009-0007-0511-4612}
\author{Mehzabin Sadat Aothoi}
\authornotemark[1]
\email{mehzabin.sadat.aothoi@g.bracu.ac.bd}
\orcid{0009-0000-4725-1040}
\affiliation{%
  \institution{Independent Researchers}
  \city{Dhaka}
  \country{Bangladesh}
}

\author{Jannatun Noor}
\correspondingauthor
\affiliation{%
  \institution{Computing for Sustainability and Social Good (C2SG) Research Group, Department of Computer Science and Engineering, United International University}
  \city{Dhaka}
  \country{Bangladesh}}
\email{jannatun@cse.uiu.ac.bd}
\orcid{0000-0001-9669-151X}


\begin{abstract}
  Drivers on ride-share applications need to evaluate each trip from an offer screen, usually within seconds and often while driving. We conducted a qualitative study to examine how these offer presentations shape decisions of drivers across ride-hailing apps: Uber, Pathao, and inDrive, on motorbikes, cars, and CNG auto-rickshaws in Dhaka, Bangladesh. We interviewed 20 drivers, collected adapted Raw NASA-TLX (RTLX) workload ratings, and discussed offer screen designs from the three apps. Drivers rated effort as the heaviest part of assessing offers, followed by mental and temporal demand. Our findings show that 14 of 19 drivers could not see whether a discount was applied to a trip, and 10 had problems on discounted trips, often receiving less cash than expected at the end. Drivers also reported that locations often appeared only as a postcode or large area, leading them to accept trips into areas they wanted to avoid. Moreover, some participants mentioned that the apps we examined made declining harder than accepting trips, to different degrees. Our findings reveal that offer screens impose workload onto drivers at the moment of decision through time limits, incomplete information, and unequal choices. We conclude by discussing offer screen design changes for more supportive and transparent ride-share platforms for drivers, especially in cash-based economies like Bangladesh.
\end{abstract}




\maketitle

\section{Introduction}
Ride-hailing platforms present trips to drivers through a single screen. A trip request usually appears with a countdown, and the driver must accept or decline it based on what the screen shows. Earlier studies in the United States describe a window of about 15 seconds \cite{rosenblat} and, more recently, fewer than 10 seconds \cite{rao}. Drivers often need to make this decision while driving, in traffic.

Prior research from CSCW and HCI has comprehensively examined platform management practices toward drivers through software. Lee et al. described this as "algorithmic management" \cite{kyung}, and later work showed how platforms gain control by withholding necessary information from drivers \cite{rosenblat, ziyi10.1145/3816984}.For instance, drivers in the United States reported that they still lack the time and location accuracy to judge offers well, and that some respond by accepting everything automatically \cite{rao}. Studies in South Asia have shown how ride-hailing reshapes work, power, and resistance in Dhaka \cite{KumarCSCW, HaqueUber, lata10.1177} and in Indian cities \cite{sehrawat, rohit, Ashique10.1145}. Less attention has gone to the offer screen itself, the interface where each trip decision is made.

A separate body of work on deceptive design, often called dark patterns, has shown how interfaces steer users toward choices that benefit a service. Countdown timers that hurry purchases \cite{Mathur10.1145} and options that are harder to decline than to accept \cite{Mathur10.1145/3411764} are two common examples. These studies have mostly studied consumers on e-commerce websites and in consumer apps \cite{Mathur10.1145, Geronimo10.1145, Gunawan10.1145}. A measurement study of gig work apps in the United States found privacy-related dark patterns \cite{pradeep2025gig}, but the screens that workers use to evaluate work have rarely been studied directly. These screens differ from consumer screens in two ways: refusing trips can affect a driver's income and standing on the platform \cite{kyung, rosenblat}, and while a rider waits, drivers are bound by time constraints for operational needs.

This paper examines offer screens from popular ride-share apps: Uber, Pathao, and inDrive in Dhaka, Bangladesh. The setting differs from earlier studies in several ways. Drivers mostly use three platforms with different dispatch designs, including fare bidding on Pathao and inDrive. They drive motorbikes, cars, and CNG auto-rickshaws, three-wheeled vehicles that run on compressed natural gas. Many are paid in cash, which still made up 67.2\% of the value of all transactions in Bangladesh in 2025 \cite{Saad2026Cash}. We interviewed 20 drivers and collected their ratings on an adapted Raw NASA-TLX by asking them to recall their experiences after trips or shifts. Using a semi-structured interview, we asked about barriers in the offer screens of the apps they use to explore what made them difficult to comprehend. We analyzed discounts and payment issues, examined the offer and receipt screens of three apps, explored drivers' strategies, and asked what changes they want to improve their experience. To obtain offer screen samples, we asked participants to share some screenshots and searched through a Facebook group-\emph{Pathao Rider of Bangladesh}-based on a participant's suggestion. This group, with over 100k users, is popular among all platforms' ride-share drivers in Bangladesh and is used by them to share experiences, concerns, and frustrations. In this study, we address the following research questions:
\begin{itemize}
    \item \textbf{RQ1:} What workload do drivers experience when evaluating trip offers while driving, and what do they describe as contributing to it? 
    \item \textbf{RQ2:} How do offer cards on ride-hailing apps present a trip's earnings, and how does this affect drivers in a cash-based economy?
    \item \textbf{RQ3:} Which deceptive patterns, if any, appear on the offer cards of Uber, Pathao and inDrive, and how would drivers prefer these cards to change?
\end{itemize}

Our findings reveal that evaluating offers is demanding, with a median R-TLX score of 61.7 out of 100, and drivers linked this to short times, ambiguous locations, and offers that arrived in the middle of traffic. Most participants reported they could not see whether a discount was applied and often received less cash than the offer suggested, creating operational issues such as being unable to refuel or withdraw until they reached a certain limit. We also find deceptive design choices by ride-share apps that make declining a trip harder than accepting, to varying degrees. To combat these challenges, participants employed strategies such as relying more on their experience and local knowledge or leaving ride-share altogether. Moreover, drivers shared preferences and insights to enhance the trip-offer system. Overall, we contribute to understanding the causes of workload demands from ride-share offer screens, demonstrate the need for transparent fare details, and suggest design directions to improve the drivers' experience in ride-sharing systems. In summary, we make the following contributions:
\begin{itemize}
    \item We show that although drivers now see more of a trip than earlier studies reported, they often see it in a form they cannot use, resulting in what we call "blurry acceptance" and imposing workload through offer cards with short timers, vague locations, and penalties for canceling.
    \item We obtain empirical evidence that in a cash-based economy, hiding discounts and payment details on the offer card reduces the cash drivers have in hand, not only their total earnings.
    \item We argue that dark-pattern frameworks developed for consumers need adjustments for workers, and derive design implications grounded in real drivers' perspectives.
\end{itemize}

\section{Related Work}
\subsection{Ride-share Drivers in Cash-First Economy}
Bangladesh's economy remains predominantly cash-based. According to the central bank's latest annual report, 67.2\% of all transactions in 2025 were still conducted in cash, despite the national initiatives of the Bangladesh Bank to foster a cashless society \cite{Saad2026Cash}. Additionally, consumers often receive digital payments only to withdraw them as cash, and this system makes people reluctant to go cashless when they must frequently convert digital balances \cite{Dewan2026Cashless}. 

Ride-hailing in Bangladesh has developed around cash. Uber initially launched in Dhaka with cash payment options only, and digital payments saw little use until around mid-2017 \cite{KumarCSCW}. They also found that promotional discounts often led to fare disputes. An interview by Haque et al. 31 with Uber drivers and 10 car owners in Dhaka found that many drivers do not own their cars and that drivers who earned a monthly salary shared their income with their owner or paid a fixed monthly rent \cite{HaqueUber}.  Drivers in Dhaka who did ride-sharing for a living preferred receiving cash directly from riders because it gave them a sense of instant financial control \cite{alok}. In India, Uber introduced cash payment in 2015, overriding its card-only rule \cite{sehrawat}, and drivers in Hyderabad as well, strongly preferred cash even though digital payment was available \cite{rohit}.

\subsection{Evaluating Trip Requests While Driving}
Rosenblat and Stark found that Uber drivers had about 15 seconds to respond to a request, that they did not see the destination or fare before accepting, and that they risked deactivation if they canceled a trip that turned out to be unprofitable \cite{rosenblat}. They argued the system was predicated on denying drivers information \cite{rosenblat}. Uber and Lyft both monitored drivers' acceptance rates, paid drivers with high acceptance rates a guaranteed hourly rate, and could review or deactivate drivers with low ratings and acceptance rates \cite{kyung}. Almost a decade later, Rao et al. found that drivers typically had less than 10 seconds to decide and recommended publishing a regular transparency report \cite{rao}. Drivers have asked for more information through greater transparency. In participatory design sessions, Zhang et al. have identified information asymmetries and manipulative incentives as harms to the well-being of drivers and have proposed designs such as information translucency \cite{angie}.

NASA-TLX is one of the most widely used measures of driver workload, and high mental workload has been shown to lead to slower reaction times, reduced ability to perceive danger, and more errors \cite{Faidah04052026}. A study of ride-share drivers in Indonesia where motorbike taxis are the norm, much like in Dhaka, found high levels of workload. 10 of the online motorbike taxi drivers had a mean NASA-TLX score of 74.2 \cite{Kusmasari}, and on another study, of the 30 Gojek drivers studied, 86\% had a high workload and 11\% had a very high workload \cite{Prabaswari_2020}.  Research on in-vehicle interfaces has mentioned that touchscreens are widely criticized for taking drivers' eyes off the road. On the other hand, speech interfaces are said to reduce off-road glances but still pose distractions \cite{electronics13132563}.  

\subsection{Deceptive Design: From Consumer to Worker Interfaces}
Ride-hailing platforms control drivers' behavior through their apps. Rosenblat and Stark argued that employer nudging carries more control than consumer nudging. They pointed out Uber’s institutional nudging, implied by surge pricing, heat maps, incentives, and frequent alerts \cite{rosenblat}. Certain app design choices have also been identified as problematic for drivers. Among them, gamification and differential incentives were one of the main issues \cite{angie}. Furthermore, the quests were reported to be misleading because they did not mention how much extra money a driver could earn \cite{rao}. Dubal referred to these offers, bonuses, surges, and quests as “wage manipulators” and found that drivers who relied on weekly quests often felt manipulated or tricked \cite{Dubal2023Algorithmic}.

Information related to payment is often hidden on trip-request offer cards, and some platforms even show no fare at all. At the time of Ashkrof et al.'s study, drivers in the United States and the Netherlands could not see the trip fare or final destination before accepting a ride \cite{ASHKROF2022103783}, and in Uber's "rate card" regions, earnings are revealed only after the ride is completed \cite{rao}. Even when the fare is shown, its calculation may still be ambiguous. Under Uber's upfront pricing, drivers see a base fare but are unaware of how it is calculated \cite{Dubal2023Algorithmic}. Moreover, drivers have found fare breakdowns to be inaccurate and not clear enough to predict earnings, with only a few seconds to do the math before accepting \cite{rao}.

Studies on gig work beyond ride-sharing have highlighted the effect of deceptive designs. Analyzing 400 Reddit posts by Instacart workers, a US-based grocery delivery app, Ramesh et al. found that ambiguity, combined with gamified incentives, shaped workers' behavior \cite{ramesh}. A study of 16 gig platforms in the United States found dark patterns that put workers' privacy at risk, including extensive nagging by phone and email \cite{pradeep2025gig}. Building on Dubal's work, Taylor argues that new laws should prohibit employers from using dark patterns against workers \cite{taylor2023next}.

\subsection{How Drivers Cope with Uncertainty and Temporal Pressure}
Drivers have to decide on a trip from the offer card in a very short time. A driver in Lee et al.’s study explained that he has about 12 seconds to judge a trip request, but the pickup location on the map is so zoomed in that it becomes difficult to decide whether to go there. This, along with acceptance-rate cut-offs, leads drivers to accept as many trips as possible \cite{kyung}. Some drivers stop deciding altogether to protect their acceptance rate; one driver reported setting his app to auto-accept, and some also reported taking safety risks to cope with short time and incomplete location information \cite{rao}. To cope with the ambiguity, drivers try different approaches. One driver asked riders which school or town they were going to, so he could determine where a trip would end \cite{rao}. Women ride-sharing drivers in Ghana checked passengers' profiles before accepting, declined requests to unfamiliar areas, and limited their work to hours they thought to be safer \cite{bukari2026lived}. In Hyderabad, many drivers avoided high commissions by asking riders to cancel the booking and completing the trip off the platform \cite{rohit}. Uber drivers in Dhaka do the same through “khep”, offering a lower fare directly, which lets them work around algorithmic control and earn extra income \cite{lata10.1177}.

\section{Methods}
In November 2026, we interviewed 20 ride-sharing drivers, including CNG (5), bike (8), and car (7) drivers, who worked full-time or part-time through Uber, Pathao, inDrive, or other platforms. Each interview included both closed-ended and open-ended questions, as well as an adapted Raw NASA-TLX (RTLX) workload rating for evaluating offers.

\subsection{Ethics and Privacy Statement}
The Institutional Research Ethics Board (IREB) reviewed and approved the study in accordance with established ethical guidelines before data collection began. All procedures adhered to the IREB’s requirements for research involving human participants. All participants were 18 years of age or older and thus legally considered adults under local regulations. Informed consent was obtained from each participant before their involvement in the study. Before each session, participants received a clear briefing on the study’s purpose, potential risks, data collection methods, and how their information would be processed and stored. They were explicitly informed of their right to withdraw from the study at any time without penalty or consequence, and this right was reiterated at the beginning of every interview. 

Data collection used a combination of in-person and phone interviews. All sessions were audio-recorded with the participants’ prior consent. The research team deleted recordings upon completion of analysis. To ensure confidentiality, the research team assigned a code to all participants during transcription.

\subsection{Study Design}
We conducted interviewer-administered questionnaires with open-ended follow-up questions. Two researchers conducted the interviews in Bangla. They read each question aloud, recorded the answers on a form, and audio-recorded the interview with the participant's consent. Before the main study, we ran two pilot interviews to test the questions. These pilots are not part of our data.

We recorded 20 interviews, 11 in person and 9 by phone which lasted 35 to 65 minutes, with a median of about 40 minutes. One interview (P5) ended after the NASA-TLX ratings and a few additional questions; we included its complete RTLX portion for workload analysis. Some participants continued by phone after their trips, and these interviews were typically longer as drivers were not in a hurry. Motorbike and CNG drivers received 200 BDT, and car drivers 300 BDT, which is slightly more than typical app earnings for similar durations. Two drivers declined payment and expressed satisfaction in participating.

We focused on Uber, Pathao and inDrive, the main ride-hailing apps in Dhaka. Some drivers also used other apps, such as Garibook. We did not exclude these when drivers compared apps, because drivers often switch between several apps. We included motorbike, car, and CNG drivers because all three are widely used for ride-hailing in Dhaka. We also included one Bangladeshi driver who works in Perth, Australia (P13), with Uber and DiDi. We also wanted to include drivers from other countries, but this was not feasible within our timeline; we plan to extend the study to other countries in future work.

The protocol (Appendix \ref{subsec:interview-protocol}) began with background questions about the driver's vehicle, phone placement, and app usage to understand each driver's context. Drivers then rated six workload items (Appendix \ref{subsec:nasa-tlx}) before any discussion of offer design to avoid biasing their responses. We next asked about drivers' preferences, including needed information, preferred app design, and interest in one-tap acceptance, before discussing problems to prevent influencing their stated preferences. The following section addressed the offers themselves, including offer accuracy, accidental acceptance, accept and decline options, acceptance rates, discounts, and payout, addressing RQ2 and RQ3. We concluded with drivers' broader perspectives and suggestions for improving offers.

Both bilingual authors listened to all the recordings, transcribed and translated them into English, and compared our versions. Quotes in this paper are our translations.

\subsection{Workload Measure}
To address RQ1, we used an adapted Raw NASA-TLX (RTLX). We rewrote the six NASA-TLX subscales \cite{HART1988139} to focus on one task: judging a trip offer card while driving. For example, the temporal demand item asked how hurried drivers felt by the countdown timer when deciding to accept or decline. Appendix \ref{subsec:nasa-tlx} lists all six items.

Drivers provided these ratings immediately after the background questions and before any questions about offer design, to avoid influencing their responses. As intended, we collected ratings after the task \cite{HART1988139}: drivers rated their experience of judging offers while driving only after they had stopped, since collecting ratings during driving would have been unsafe.

For in-person interviews, we used the NASA-TLX app. For phone interviews, we explained the scale (any number between 1 and 10) and entered the values into the app. As in NASA-TLX, the performance scale runs from good to poor, so higher values indicate poorer performance across all six subscales. We did not use the pairwise weighting step of the original procedure \cite{HART1988139} and reported each subscale and the unweighted mean of the six, the raw TLX score.

\subsection{Offer-Screen Walkthrough}
To examine how the apps present offers, we used the walkthrough method, which involves the step-by-step observation and documentation of an app's screens and features \cite{light2018walkthrough}. Because we could not receive driver offers ourselves, we adapted the method to screenshots of real offers. We focused on three stages of everyday use: receiving an offer, reading it, and accepting or declining it, followed by the in-trip and receipt screens. Examining interfaces directly is common in deceptive design research. Earlier studies examined screenshots of countdown timers on shopping websites \cite{Mathur10.1145}, classified the dark patterns in 240 mobile apps using Gray et al.'s taxonomy \cite{Geronimo10.1145}, and registered as workers on 16 gig platforms to observe what information they collect \cite{pradeep2025gig}. In ride-hailing research, Rao et al. gathered screenshots from drivers' online communities to ground their interviews \cite{rao}.

We collected screenshots of 23 unique screens: 7 Uber offer screens; 12 Pathao screens (5 offers, 4 in-trip screens and 3 receipts, including three before-and-after pairs from the same trip); and 4 inDrive screens (a request list and 3 request details). Seven screens came from participating drivers' phones and the rest from drivers' public posts in Facebook driver groups. We blurred rider names, photos, street addresses, and trip identifiers.

The two researchers independently described each screen element using the walkthrough method and noted the arrangement of buttons and fields, available functions, wording, and visual design \cite{light2018walkthrough}. They mapped each element to strategies in Gray et al.'s ontology \cite{Gray10.1145/3613904.3642436} and attributes described by Mathur et al. \cite{Mathur10.1145/3411764}. Lastly, they compared the findings and resolved differences through discussion. The mapping is provided in Table~\ref{tab:offer-screen-mapping}.

\subsection{Recruitment}
We used convenience and snowball sampling to recruit drivers. We approached drivers at common gathering points in Dhaka and those who had just completed trips. We recruited two of the 20 drivers after the researcher’s own ride and one driver from Perth, Australia, who was a Bangladeshi acquaintance of our relative. Our goal was to achieve variation in vehicle type, platform, and experience, rather than a representative sample.

Participants may respond in ways they believe the interviewer prefers \cite{dell2208589}, and drivers interviewed by passengers may worry about their ratings. To address this, for the two drivers recruited after our own trips, we rated the trip before starting the interview to prevent responses from influencing ratings. We also read our detailed motivation aloud to each participant and presented our office ID cards to confirm our identity.

\subsection{Participants}
Table~\ref{tab:demographic-info} summarizes the 20 participants, numbered from P1 to P20 in the order we interviewed them. All were men. Eleven participants were aged 25 to 34, four were 35 to 44, four were 45 to 54, and one was 18 to 24. Eight drove motorbikes, seven drove cars, and five drove CNG auto-rickshaws.

Nineteen participants used Uber, 15 used Pathao, and 7 used inDrive. Two also mentioned other apps (Garibook and DiDi). Eighteen participants used more than one app, which is typical for ride-hailing drivers. Eight had over three years of experience, six had one to three years, three had six months to one year, and three had less than six months. Twelve drove more than 40 hours per week, and twelve worked exclusively in ride-hailing. Nineteen participants worked in Dhaka. One participant (P13), a Bangladeshi driver, worked in Perth, Australia, using Uber and DiDi.

\begin{table}[!h]
  \caption{Demographic information of participants}
  \label{tab:demographic-info}
  \begin{tabular*}{\textwidth}{llllllll}
    \toprule
    \textbf{Participant} & \textbf{Age} & \textbf{Full-time} & \textbf{Experience} & \textbf{Vehicle} & \textbf{Hours/week} & \textbf{Platforms} & \textbf{Location} \\
    \midrule
    P1 & 35-44 & Yes &  > 3 years & CNG & > 40 & Uber, Pathao & Dhaka, BD \\ 
    P2 & 25-34 & No & 1-3 years & Bike & 21–40 & Uber, Pathao & Dhaka, BD \\ 
    P3 & 25-34 & Yes & < 6 mo & Bike & > 40 & Uber, Pathao & Dhaka, BD \\
    P4 & 25-34 & Yes & < 6 mo & Car & > 40 &	Uber, Pathao & Dhaka, BD \\ 
    P5 & 25-34 & Yes & 1-3 years & CNG & > 40 & Uber, Pathao & Dhaka, BD \\
    P6 & 35-44 & No & > 3 years & Bike & 21–40 & Uber, Pathao & Dhaka, BD \\
    P7 & 25-34 & Yes & 6 mo to 1 year & Bike & > 40 &	Uber, Pathao, inDrive & Dhaka, BD \\
    P8 & 25-34 & No & < 6 mo & Bike & 21–40 & Uber, inDrive & Dhaka, BD \\
    P9 & 45-54 & No & > 3 years & Car & > 40 & Uber, inDrive & Dhaka, BD \\
    P10	& 25-34 & No & 6 mo to 1 year & Bike & 10–20 & Uber, Pathao, inDrive & Dhaka, BD \\
    P11 & 18-24 & No & 1-3 years & Bike & 21–40 & Uber, Garibook & Dhaka, BD \\
    P12	& 45-54 & Yes & 1-3 years & CNG & 21–40 & Pathao & Dhaka, BD \\
    P13 & 25-34 &	No & 6 mo to 1 year & Car & 10–20 & Uber, Didi & Perth, AU \\
    P14	& 45-54 & Yes & > 3 years & Bike & > 40 & Uber, Pathao & Dhaka, BD \\
    P15	& 45-54 & Yes & > 3 years & CNG & > 40 & Uber, Pathao & Dhaka, BD \\
    P16 & 35-44 & Yes & 1-3 years & CNG & > 40 & Uber, Pathao & Dhaka, BD \\
    P17	& 25-34 & Yes & > 3 years & Car & > 40 & Uber, Pathao, inDrive & Dhaka, BD \\
    P18 & 25-34 & Yes & > 3 years & Car & > 40 & Uber, Pathao, inDrive & Dhaka, BD \\
    P19 & 25-34 & Yes & 1-3 years & Car & > 40 & Uber, Pathao, inDrive & Dhaka, BD \\
    P20	& 35-44 & No & > 3 years & Car & 21–40 & Uber & Dhaka, BD \\
    \bottomrule
  \end{tabular*}
\end{table}

\subsection{Data Analysis}
Both authors transcribed the recordings and translated them into English, then cross-checked each other's translations. Because translation involves interpretation \cite{vanNes2010}, we re-listened to the Bangla recording, with a few minutes of context, whenever an answer's meaning was unclear.

We used thematic analysis \cite{Braun01012006} on the open-ended answers and time-stamped excerpts from the recordings. An AI assistant (Claude Opus 5.5, Anthropic) was used to generate the initial codebook based on our anonymized dataset and interview notes. We then reviewed and made adjustments, such as removing codes outside our scope and merging overlapping ones. Prior work has found that LLM-assisted thematic coding can be comparable to human coding \cite{dai-etal-2023-llm}. Using this revised codebook, both authors coded all interviews independently and discussed every difference until we agreed. For this reason, we did not calculate an agreement score between coders, such as Cohen's kappa \cite{McDonald3359174}. Finally, we organized the themes around our three research questions (Appendix~\ref{tab:codebook-themes}).

\section{Findings}
We organize our findings by three broad areas that reflect our research questions and show the challenges drivers experience in ride-share applications: (1)~the workload imposed on them and their handling strategies, (2)~presentation of fares on offer cards and challenges, and (3)~deceptive patterns and information preferences.

\subsection{Offer Evaluation Workload While Driving}
Participants expressed that interacting with offers from ride-share apps while driving caused increased workload. They attributed this to urgency and greater multitasking effort, which affected driving attention and safety. They explained several strategies to avoid the adverse effects.

\subsubsection{\textbf{Effort and Time Pressure}}
\label{subsec:time-pressure}
Participants consistently reported that evaluating offers in the middle of a trip was demanding. The median raw TLX score was 61.7 out of 100, with individual scores ranging between 25.8 and 88.3 Table~\ref{tab:overall-nasa-tlx}. Effort had the highest median (80), followed by Mental Demand and Temporal Demand (67.5 each). The median for Performance was 45, on a reverse-scored scale where higher values mean poorer performance. Drivers rated their perceived success in picking good trips as middling. Physical Demand varied most among drivers, with the middle half of ratings ranging from 18.75 to 96.25. For comparison, 10 online motorbike-taxi drivers in Indonesia had a mean NASA-TLX score of 74.2 using the weighted version of the measure and asking about work in general \cite{Kusmasari}. In contrast, we used raw ratings of one moment, the moment of judging one offer by recalling the experience, so the numbers are not directly comparable.

\begin{table}[!h]
\caption{Adapted Raw NASA-TLX ratings for evaluating trip offers while driving (0 to 100, N = 20). For performance, higher values mean poorer performance.}
\Description{The table shows R-TLX scores for evaluating trip offers while driving. For performance, higher values mean poorer performance. The median Raw TLX score was 61.7 considering all 6 dimensions, and it ranged from 25.8-88.3.}
\label{tab:overall-nasa-tlx}
    \begin{tabular*}{\textwidth}{@{\extracolsep{\fill}}llll@{}}
    \toprule
    \textbf{Subscale} & \textbf{Median} & \textbf{Middle 50\%} & \textbf{Range} \\ \midrule
    Mental Demand   & 67.5   & 45-80       & 10-100    \\
    Physical Demand & 57.5   & 18.75-96.25 & 10-100    \\
    Temporal Demand & 67.5   & 50-90       & 10-100    \\
    Performance     & 45     & 18.75-75    & 10-100    \\
    Effort          & 80     & 58.75-91.25 & 15-100    \\
    Frustration     & 52.5   & 45-80       & 10-95     \\ \midrule
    Raw TLX         & 61.7   &             & 25.8–88.3 \\
    \bottomrule 
    \end{tabular*}
\end{table}

\begin{figure}[!h]
  \centering
 \includegraphics[width=0.6\linewidth]{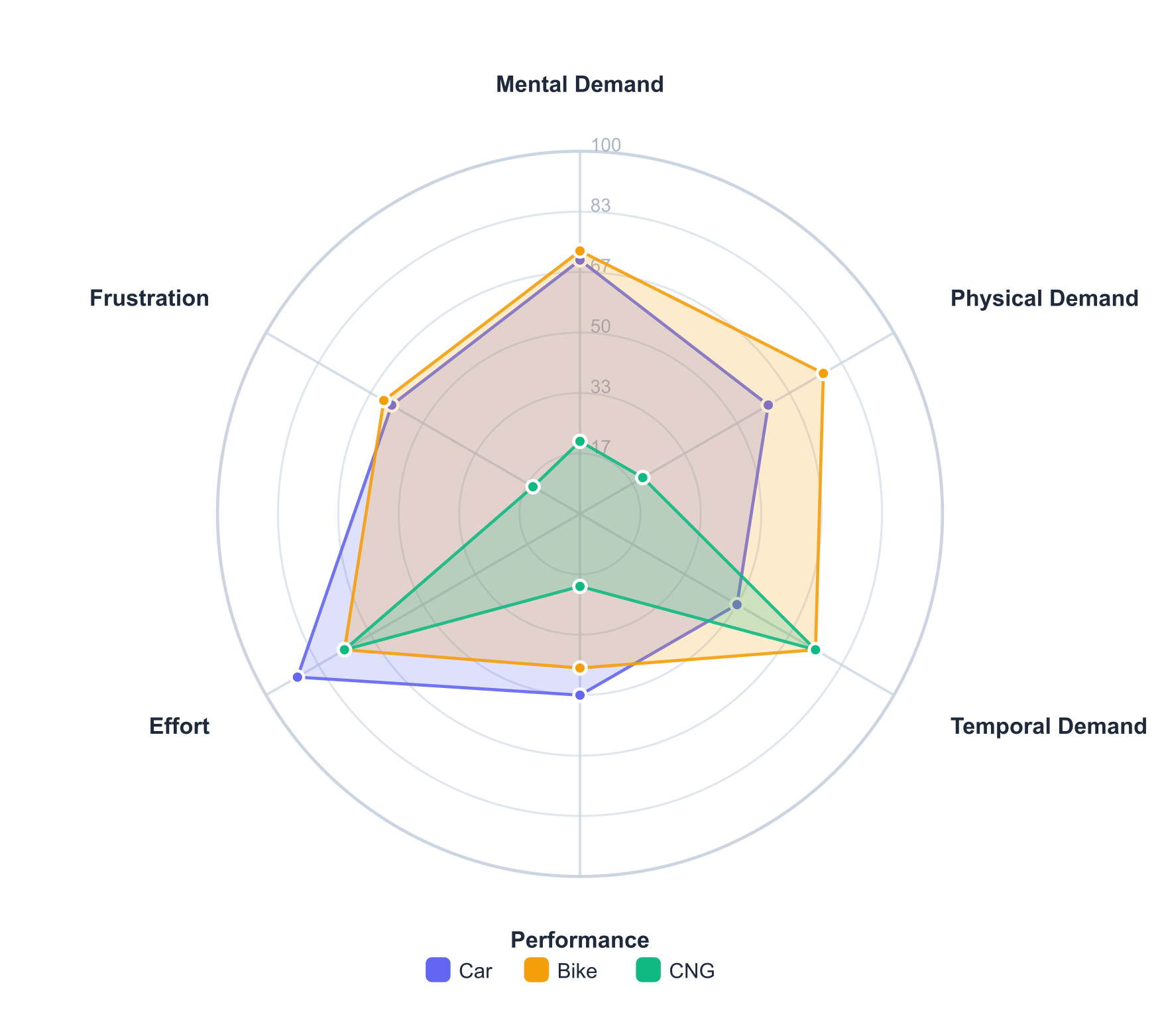}
  \caption{Radar chart of workload differences by vehicle type.}
  \label{fig:radar-chart-nasa-tlx}
  \Description{A six-axis radar chart showing median NASA-TLX scores for Mental Demand, Physical Demand, Temporal Demand, Performance, Effort, and Frustration. Car and motorbike drivers reported higher workloads across most dimensions compared to CNG drivers. Effort and Temporal Demand ratings were consistently high among all vehicle drivers.}
\end{figure}

Workload differed by vehicle type, as illustrated in Figure \ref{fig:radar-chart-nasa-tlx}, although the groups are small and the comparison is descriptive. The median raw TLX was 76.7 for the 7 car drivers, 64.2 for the 8 motorbike drivers, and 36.7 for the 5 CNG drivers. Workload depends on driver characteristics such as experience level as well as on the vehicle and task \cite{Kusmasari}, so these differences may reflect more than the app offer screens themselves. Three out of five CNG drivers self-identified as lacking formal education, which may also have served as a contributing factor.

5 drivers reported that the offer timer was too short and asked for more time. P17 (Car) said, \emph{``The time to accept a trip is far too short. It is so difficult to read all the details and decide before another driver claims the ride''}. Drivers disagreed about how much time each app allowed. P20 (Car) claimed, \emph{``The offer time is longer in Pathao''}, while P1 (CNG) opposed, saying that Uber's offers stayed longer on screen and used larger text. Three drivers described competing with other drivers for the same request. P1 (CNG) explained \emph{``Pathao shows a trip to numerous nearby drivers at once and anyone can accept it''}, and P17 (Car) said, \emph{``One request goes out to multiple drivers so I have to constantly be on alert and keep an eye out.''}

Some drivers, including most CNG drivers, described accepting first and confirming the details later. P20 (Car) reflected:
\begin{quote}
    \emph{``I need to accept just to check the details and realize I don't want to go to the destination. So I need to cancel but then my cancellation rate takes a hit.''} (P20, car).    
\end{quote}

P18 (Car) observed that for requests sent to many drivers, \emph{``drivers accept them without reading any info.''} CNG drivers P1, P15, and P16 all said they do not check the offer details because they lack the ability to read. Since only a few drivers described this directly and we did not take educational background into account, we treat it as an observation that needs further study rather than a general pattern.

\subsubsection{\textbf{Attention, Safety, and the Law}}
14 of 19 drivers reported that countdown bars or animated maps pulled their eyes away from the road, and 9 of 19 said that timers or alerts affected their hand precision while driving. 12 of 20 said their stress levels rose when several trip requests were offered in quick succession. On average, offers arrived during turns or complex traffic a moderate amount of time (median 3 on a scale of 1 to 5, meaning Never and Very Often, respectively). 8 drivers expressed concerns over cards that needed extra taps or scrolling. P6 (Bike) complained, \emph{``Both Uber and Pathao require multi-tapping for information. I think this is very dangerous and I will die while doing this.''}. Another driver said:
\begin{quote}
    \emph{``When trip requests are shown, I lose concentration while driving, and if anything appears suddenly in front of me during that time, I feel the chances of accidents increase.'' (P8, Bike)} 
\end{quote}

Drivers were divided on whether interacting with the phone to respond to offers conflicted with traffic laws: 8 of 19 said yes, 9 said no, and 2 were unsure. P9 (Car) mentioned receiving traffic warnings, and P20 (Car) described being questioned by a police officer for being stationary at a place where parking was not allowed while he communicated with a rider. The driver from Perth, P13 (Car) noted a contrast, \emph{``In Australia, ride-share drivers are legally allowed to touch their phone for a few second while driving to accept a trip.''} However, he further explained that drivers sometimes do get charged for using their ride-share apps but with concrete proof of their activity, their charges can be waived.

\subsubsection{\textbf{Strategies for Coping}}
Participants developed a variety of different strategies to handle trip offers safely while driving. 2 CNG drivers reported slowing down or stopping to read the card. P16 shared their concern about trip requests: \emph{``This (offers while driving) requires us to park the vehicle on the side to see the card. Otherwise, I will get into an accident.''} P5 (CNG) noted, \emph{``When an offer is incoming, I slow my CNG and go to a side of the road to check all the information.''}  Some of the other participants checked offers only when stationary. P9 (Car) said, \emph{``I only turn on both the apps when I am idle,''} and P6 never used their phone while driving. Phone placement affected the way drivers could interact with their phones. Several motorbike drivers kept their phones in their pockets, and car drivers mentioned door compartments and dashboard phone mounts. P17 (Car) noted the additional steps this created: \emph{``my phone stays locked, so first I have to unlock my phone then check and accept the trip.''}

\begin{figure}[!h]
  \centering
 \includegraphics[width=0.6\linewidth]{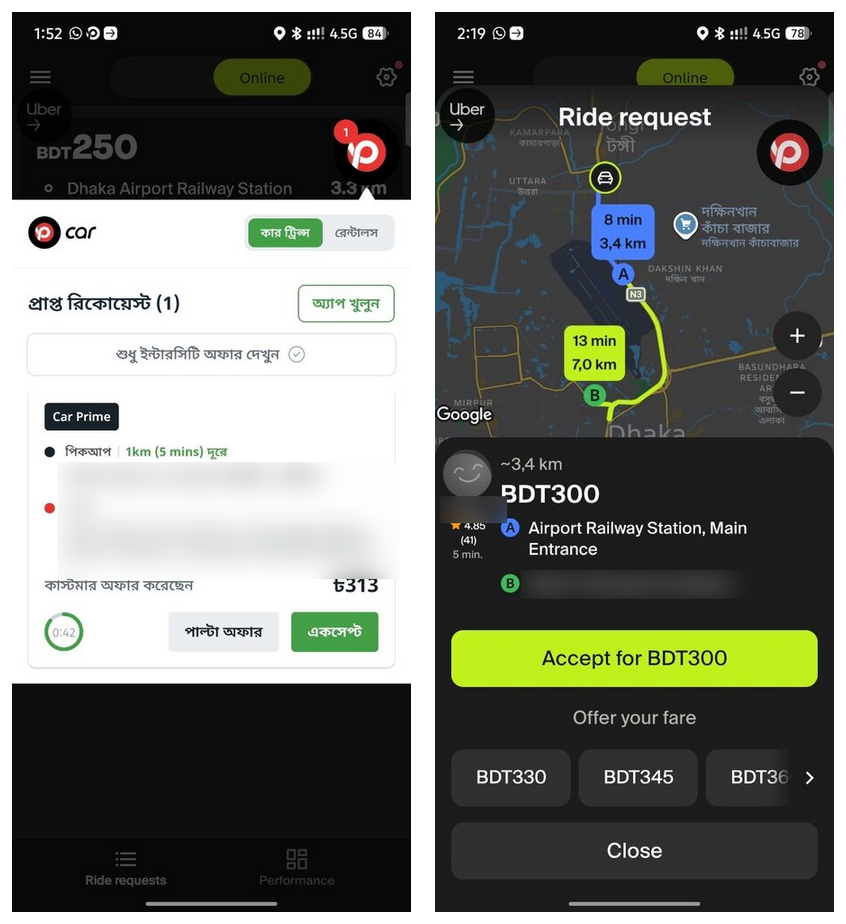}
  \caption{Bidding and several apps' usage at once. (a) Pathao car request in Bangla: "customer has offered  BDT 313", with counter-offer and accept buttons and a 42-second countdown, shown on top of an inDrive request, with Uber's floating button at the top left. (b) inDrive request with ready-made higher counter-offers and a grey "Close" button, with Uber's and Pathao's floating buttons visible. Addresses and rider name blurred.}
  \label{fig:overlapping-apps}
  \Description{A six-axis radar chart showing mean NASA-TLX scores for Mental Demand, Physical Demand, Temporal Demand, Performance, Effort, and Frustration. Car and motorbike drivers reported higher workloads across all dimensions compared to CNG drivers. Effort and Temporal Demand ratings were consistently high among all vehicle drivers.}
\end{figure}

16 drivers described switching between multiple platforms. They compared offers across apps and chose the most seemingly profitable, closed the other apps after accepting, prioritized one app, or used two phones. P19 (Car) noted, \emph{``I check all the apps and choose the one that seems profitable. I close the other ones after accepting.''} The screens we examined reflected this, as at least 10 of the 23 screens showed a second app's floating widget or pop-up on top of the active app, shown in Figure~\ref{fig:overlapping-apps}.

Alert notifications were not reported as a particular point of concern. 10 of 19 drivers rated alert sound and vibration as the lowest point of annoyance, with a median of 1 out of 5. Several drivers valued loud alerts in traffic, with one participant, P2 (Bike), saying, \emph{``I do not find the notification sound annoying, in fact while driving in a very noisy area it helps us to realize that an offer has come.''} However, many drivers wanted control over the volume. For instance,
\begin{quote}
    \emph{``When I am outside, I appreciate the high-pitch notifications, but when I am not, it is a bit annoying. So, having the option to control it would be great.'' (P18, Car)}
\end{quote}

Participants' views differed on the timing of new trip requests arriving during an ongoing trip. 10 of 18 drivers wanted new offers only after a trip ended and 3 only after they consented to receive them. P17 (Car) found it \emph{``very annoying''} to receive requests during a ride, while P12 (CNG) said, \emph{``It's better if they show [offers] while in a ride because in that way I do not need to wait for the next trip.''} Overall, the common theme was wishing for an ability to choose.

\subsection{Information Presentation on the Offer Card}
Participants pointed out numerous issues with the information presented on ride-share platforms, including unclear pickup and destination locations, missing passenger details, and the need to guess when deciding on a trip. They also noted their preference for required fields that would help them properly evaluate a request.

\subsubsection{\textbf{Vague and Uneven Locations}}
Our findings reveal that locations were the most prevalent challenge in information consistency. 8 of 14 drivers named the fare and drop-off location, and 5 reported that pickup locations were the most common information they were misled about. 6 drivers complained that locations were often shown only as a postcode or a large area, as characterized by one driver:
\begin{quote}
    \emph{``When I see only the code number, for example, for Uttara I see only Dhaka-1230. This gives me no idea which sector of Uttara it is. Some parts are not safe, and I do not prefer to go, and some might be in the opposite direction from my home.'' (P17, Car)}
\end{quote}

Another driver remarked:
\begin{quote}
    \emph{``When an offer card just says `Jolshiri Abashon,' we don't understand the exact location because it is a huge area.'' (P20, Car)}
\end{quote}

\begin{figure}[!ht]
  \centering
 \includegraphics[width=0.6\linewidth]{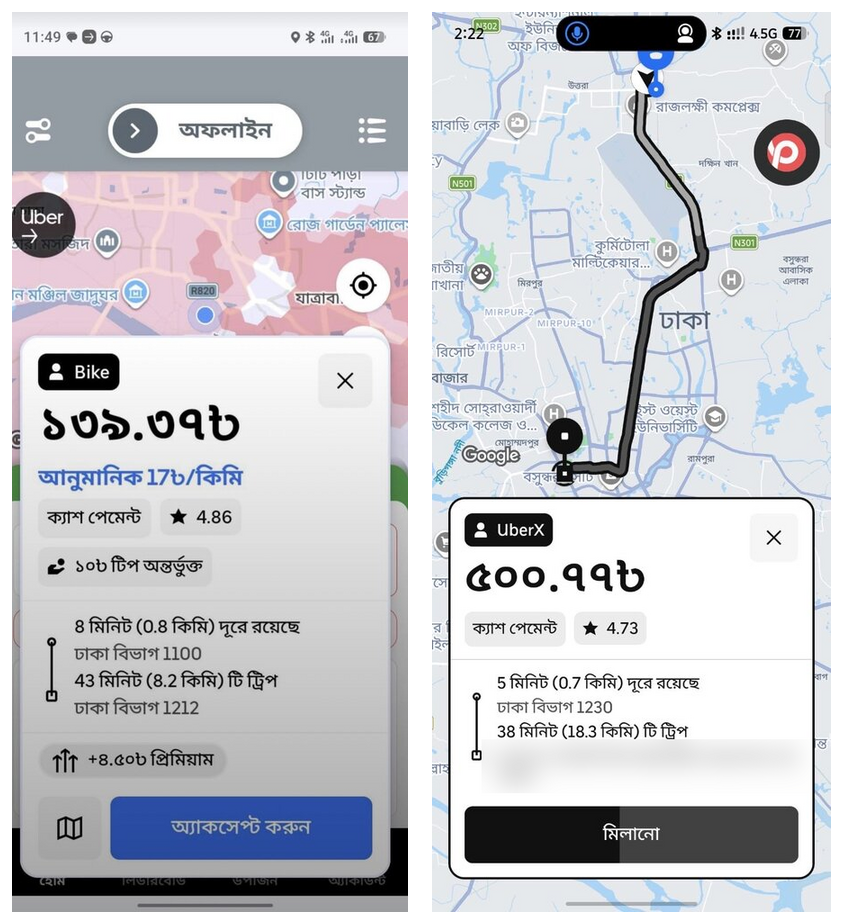}
  \caption{Uber offer screens in Bangla with locations given only as a division name and postcode. (a) Motorbike offer: pickup and drop-off both shown as Dhaka Division with a postcode; the accept button reads accept, and decline is an unlabeled 'X'. (b) UberX offer: pickup shown as Dhaka Division 1230; the accept button reads "Match" and depletes as the timer runs. Street address blurred for privacy.}
  \label{fig:uber-vague-locations}
  \Description{Two Uber offer screens in Bangla with locations given only as a division name and postcode. (a) Motorbike offer: pickup and drop-off both shown as Dhaka Division with a postcode; the accept button reads accept, and decline is an unlabeled 'X'. (b) UberX offer: pickup shown as Dhaka Division 1230; the accept button reads "Match" and depletes as the timer runs. Street address blurred for privacy.}
\end{figure}

Our analysis of the offer screen confirmed this for Uber. In 5 of the 7 Uber offer cards we examined, the pickup location was given only as "Dhaka Division," with or without a postcode, and in 4 of 7, the drop-off was given similarly, as illustrated in Figure~\ref{fig:uber-vague-locations}. Offers on Pathao provided full addresses in English and Bangla but showed a single distance figure without differentiating pickup distance from trip distance. One participant summarized the trade-off:
\begin{quote}
    \emph{``Uber shows the distance and time, which helps in calculation, but Pathao doesn't show any of these. They just show the pickup and drop-off locations, and I need to figure out everything myself'' (P19, Car)}
\end{quote}

9 drivers reported inaccurate maps, routes, or distances, such as shorter routes shown on the map than in reality on the road. 4 said the full destination appeared only after accepting a request or after picking up the passenger. Vague locations raised safety concerns for 9 drivers. One participant said:
\begin{quote}
    \emph{``I try to avoid some areas in Dhaka city, but since Uber sometimes doesn't make the exact location clear, I unknowingly accept rides in those areas.'' (P4, Car)}
\end{quote}

Another driver revealed:
\begin{quote}
    \emph{``If it's night and the destination could be in a sketchy area, I feel worried about my safety. I try to cancel that ride even if it's well-paying after accepting.'' (P8, Bike)}
\end{quote}

Drivers sensed that the card details could mislead them. 14 of 19 named at least 1 field as sometimes misleading, most often the fare and the drop-off location (8 each). P6 (Bike) put it bluntly, \emph{``Apps trick us by showing the wrong distance in kilometers''} and \emph{``I feel all apps want to trick me''}.

Drivers used several strategies to fill gaps caused by missing information. 14 participants described rules of thumb, commonly comparing the distance with the fare and time, as remarked by P3, \emph{``The time spent on a trip also has a value.''} 5 drivers phoned the rider before confirming a request, which cost them time and money. P20 (Car) added, \emph{``showing more info, especially detailed location, is better, which mitigates back-and-forth calls with passengers.''} 5 drivers checked maps, inside the app or in Google Maps, and 8 said they rejected or canceled trips when the information was unclear. P6 (Bike) shared, \emph{``I do not feel safe when the location is unclear and so I reject the trip.''} For 3 CNG drivers, however, reading itself was the obstacle, as P15 said, \emph{``I am not very educated, so I can’t read info on the cards that well. I only notice the fare.''} P1 (CNG) explained, \emph{``It doesn’t matter what info is shown in an offer because I can’t read. I finalize a trip only after speaking with the passenger over the phone.''} P16 (CNG) suggested that the offer cards would be more helpful if they were \emph{``distinguishable through icons instead of text.''}

\subsubsection{\textbf{Fare Discrepancy and Outcome}}

\begin{figure}[!ht]
  \centering
 \includegraphics[width=0.6\linewidth]{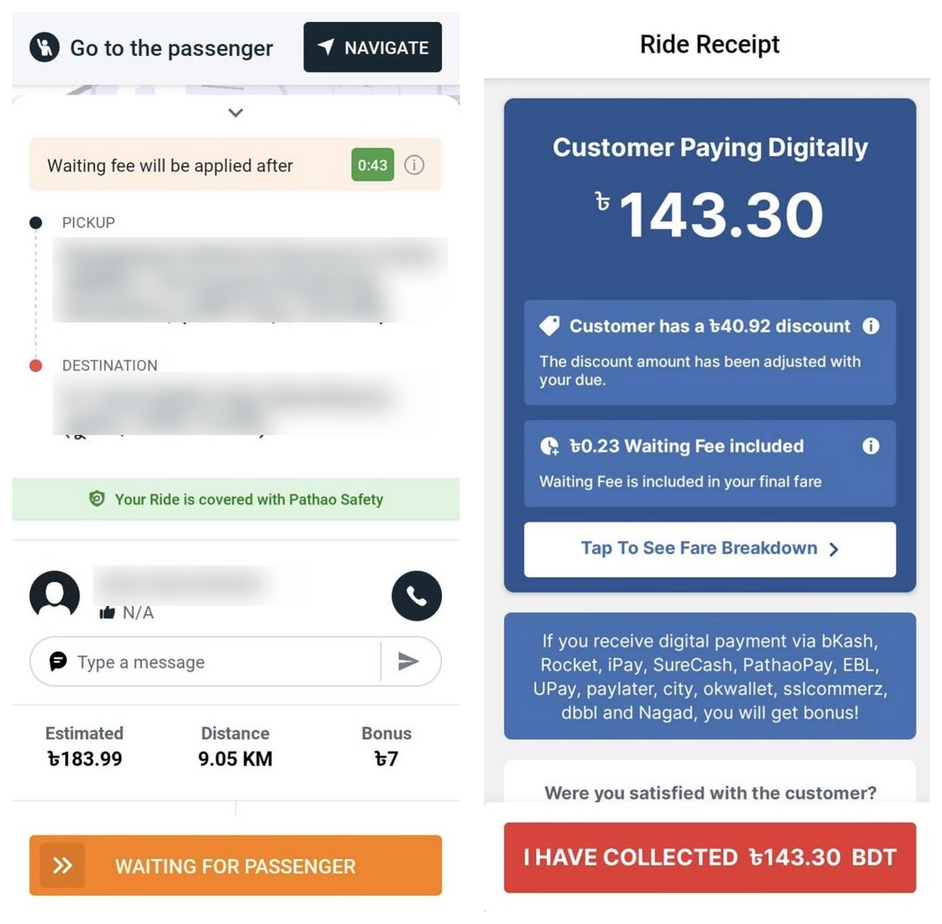}
  \caption{A Pathao trip's fare before and after. (a) In-trip screen showing an estimated fare of BDT 183.99 and no discount. (b) Receipt showing that the customer had a BDT 40.92 discount, "adjusted with your due", and BDT 143.30 final payout. Rider name and addresses blurred.}
  \label{fig:pathao-fare-breakdown}
  \Description{Discrepancy between the collectible fare before and after a trip on Pathao}
\end{figure}

Participants highlighted that some information they needed was opaque. On Pathao, none of the 9 offers or in-trip screens showed the rider's discount, but it appeared only on the end screen or on receipts, as shown in Figure~\ref{fig:pathao-fare-breakdown}. Revealing part of the price only after the trip is what Gray et al. describe as drip pricing or hidden costs, a form of sneaking~\cite{Gray10.1145/3613904.3642436}, and it fits information hiding, which obscures or delays necessary information~\cite{Mathur10.1145/3411764}. Pathao and inDrive did not show the payment method, and Uber presented the pickup only as ``Dhaka Division'' in 5 of its 7 offers, as shown in Figure~\ref{fig:uber-vague-locations}. The ``Cash payment'' badge on Uber and full addresses in two languages on Pathao show that each of these can be displayed.

Some motorbike drivers also reported operational issues, such as failing to refuel due to discounts. P8 (Bike) complained, \emph{``I needed the entire fare in cash to refuel, but due to a discount I didn't get the full amount. The discount was credited to my [digital] wallet, but I still needed the cash to refuel. I wouldn't have taken the ride if I had known there was a discount.''} P11 (Bike) also said, \emph{``I wanted to fill the fuel tank of my bike but couldn't because, for instance, I saw a fare of 200 when accepting but after ending the trip I got 120 which was insufficient for refueling.''}

\subsubsection{\textbf{Passenger Details}}
In our findings, 9 of 19 drivers considered detailed passenger information among the most crucial fields, and 7 discussed it mostly in relation to safety and accurately identifying riders. P20 (Car) reported, \emph{``The passenger's information, such as gender, photo, verification, is not provided on the offer.''} P18 (Car) remarked, \emph{``Passengers should also be registered with their photos just like drivers from a safety perspective.''} P11 (Bike) requested a photo on the offer because \emph{``a lot of new users do not understand and cannot find us.''} Not every participant shared the same view, as P2 (Bike) said he was not concerned about a rider's rating. The platforms differed in how they presented passenger details: Uber's offer showed only the rider's rating in the app, Pathao's showed a name and rating, and inDrive's showed a name, a rating, the number of ratings, and sometimes a photo.

2 drivers mentioned stops in trips were not shown on the offer, as one said:
\begin{quote}
    \emph{``Additional stops are not shown in the offer card. For example, there is a straightforward way to go to a place from pickup. But the passenger has a stop elsewhere which I could not see and so needed to take a route with more traffic.'' (P20, Car)}
\end{quote}

P13 (Car) reported riders changing the initial destination from the offer during the trip.

\subsubsection{\textbf{Data Drivers Prioritize}}
We asked participants in our interview which data fields they felt were required at a minimum for a sound decision. Drivers most often chose the fare (14 of 19), the pickup location (13), the pickup distance (11), and the drop-off location (11) as shown in Table~\ref{tab:field-preferences}. These were separate choices rather than a shared list, as answers ranged from 1 field to all 9 provided as choices. None of the drivers chose exactly these 4, and 8 of 19 included all 4 among other options. Passenger details followed with 9 selections, and fewer than half chose drop-off distance, cost per kilometer, payment method, or travel time. Rankings of each field's importance varied between drivers. P12 (CNG) said, \emph{``Seeing the fare and destination is the top priority''}, while P10 put the trip distance first, then the fare, then how far away the rider was. P11 (Bike) linked the differences in information preference to experience, saying, \emph{``The minimum amount of information to decide on a ride depends on experience''}. Our analysis showed that the choices also varied by vehicle type. The 4 CNG drivers who expressed their preferences chose only 1 or 2 fields each, either the fare or the pickup, while 11 of the 15 motorbike and car drivers chose three or more.

\begin{table}[!h]
\centering
\caption{Fields drivers chose as the minimum needed for a sound decision (multiple choice, N = 19).}
\label{tab:field-preferences}
\Description{A two-column table listing nine offer-card fields and how many of 19 drivers chose each as a minimum for a sound decision. The fare was chosen most often (14), followed by pickup location (13), pickup distance (11) and drop-off location (11). Passenger information was chosen by 9 drivers, drop-off distance by 7, and cost per kilometre, payment method and travel time by 6 each.}
    \begin{tabular}{ll}
        \toprule
        \textbf{Field} & \textbf{Drivers (of 19)} \\
        \midrule
        Fare                         & 14 \\
        Pickup Location              & 13 \\
        Pickup Distance              & 11 \\
        Drop-off Location            & 11 \\
        Passenger information/rating & 9  \\
        Drop-off Distance            & 7  \\
        Cost/km                      & 6  \\
        Payment Method               & 6  \\
        Travel Time                  & 6 \\ 
        \bottomrule
    \end{tabular}
\end{table}

Most drivers (8 of 19) looked at the fare as the very first step of evaluating an offer under a timer. Drivers were split between relying on the map and the textual representation of the distance, with 9 drivers choosing each. Those who depended on the text compared numbers, such as P18 (Car): \emph{``I consider the distance and the fare I'll get to estimate my profits''}. Drivers who focused on the map wanted to see the route, as P20 (Car) expressed, \emph{``I focus on the map more because it gives me a clearer idea of the route and helps me calculate which trip might be profitable and which trips I should avoid''}. Some explained, however, that the map was not always available. P17 (Car) said, \emph{``Need to zoom the map, but this feature is only available for exclusive requests''}. Beyond the map, P10 (Bike) and P19 (Car) requested new data, such as real-time traffic conditions, to make decisions easier.

\subsection{Deceptive Patterns and the Requested Changes}
Our analysis of offer screens and participants' descriptions revealed four patterns, to varying degrees across apps: unequal accept and decline options, obstruction of declining, hidden information, and urgency combined with incentives. We compared each element of the 23 offer screens available to us using the walkthrough method~\cite{light2018walkthrough} and mapped it to the strategies in Gray et al.'s ontology~\cite{Gray10.1145/3613904.3642436} and the attributes proposed by Mathur et al.~\cite{Mathur10.1145/3411764} in Table~\ref{tab:offer-screen-mapping}. We also asked drivers about the changes they think could improve the ride offering system.

\subsubsection{\textbf{Unequal Accept and Decline Options}}
\begin{figure}[!ht]
  \centering
 \includegraphics[width=0.6\linewidth]{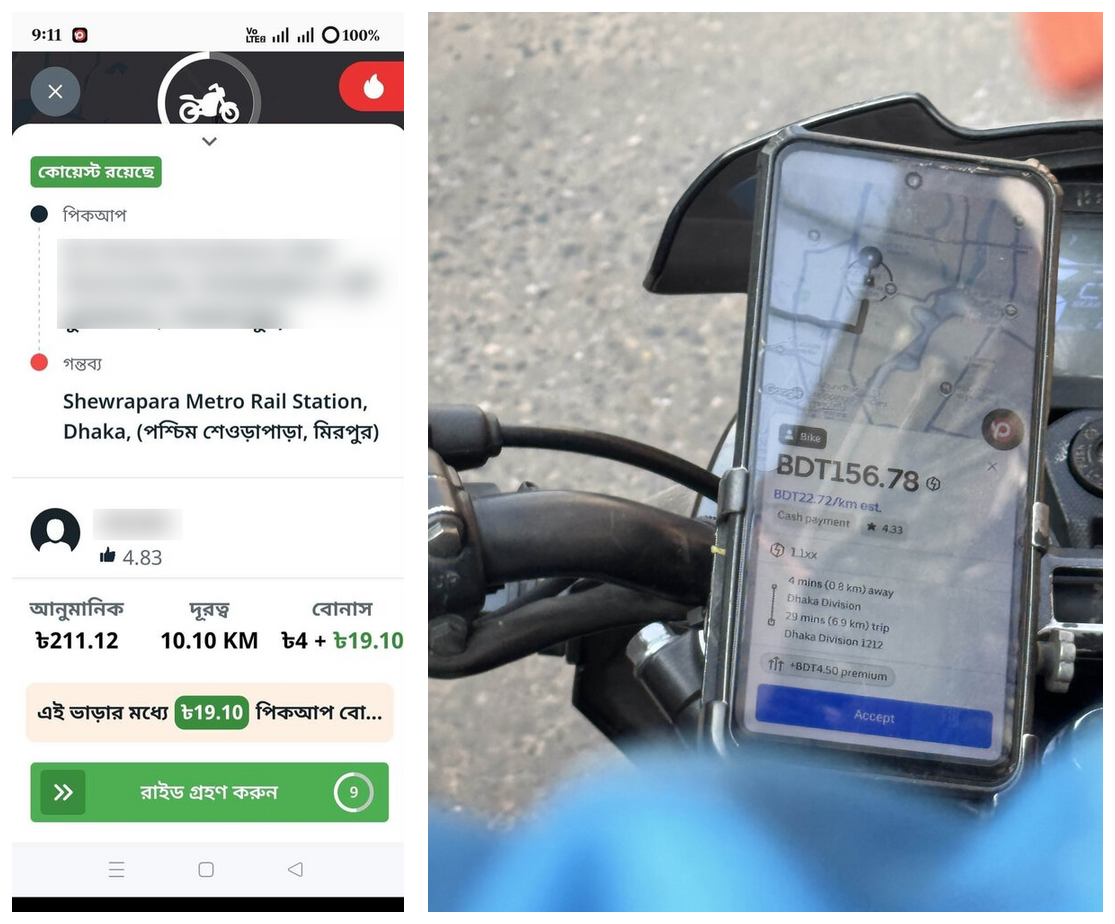}
  \caption{(a) Pathao motorbike offer in Bangla with bonus amounts and a countdown inside the accept button; decline is an ``X'' at the top left. (b) An Uber offer on a phone mounted on a motorbike's handlebar. Rider name and pickup address blurred.}
  \label{fig:pathao-uber-accept-cancel}
  \Description{Two images side by side. (a) A Pathao motorbike offer screen in Bangla. At the top left is a small grey round button with an X; below it a green badge reads "Quest available". The pickup address is blurred and the destination is Shewrapara Metro Rail Station, Mirpur. The rider's name is blurred, with a rating of 4.83. A row shows an estimated fare of 211.12 taka, a distance of 10.10 km and a bonus of 4 plus 19.10 taka. At the bottom, a full-width green button reads "Accept ride", with a countdown circle showing 9 seconds inside it. (b) A phone mounted on a motorbike's handlebar showing an Uber offer: a fare of BDT 156.78, BDT 22.72 per km, "Cash payment", a pickup 4 minutes (0.8 km) away and a 29-minute (6.9 km) trip, both given only as "Dhaka Division", a "+BDT4.50 premium" label, and a full-width blue Accept button. A small x near the fare is the only way to decline.}
\end{figure}

Across all apps, "Accept" was a large, labeled, colored button as shown in Table~\ref{tab:offer-screen-mapping}. The accept button itself acted as a countdown meter that depleted over time, and on Pathao, a countdown circle timer sat inside it. Decline buttons were smaller or less noticeable. All 7 Uber offers showed only an unlabeled ``X'' in a corner; Pathao's motorbike offers showed a small ``X'' or the word ``Skip'' visible in Figure~\ref{fig:pathao-uber-accept-cancel}; and inDrive placed a grey ``Close'' button below its counter-offers as shown in Figure~\ref{fig:overlapping-apps}. None of the platforms used the word ``Decline''. Gray et al. call it interface interference when one option is favored through the interface. In this case, it is due to visual prominence and false hierarchy~\cite{Gray10.1145/3613904.3642436} and, in Mathur et al.'s terms, asymmetry, because it places unequal burdens on the two choices~\cite{Mathur10.1145/3411764}.

Drivers were divided on whether declining was more difficult than accepting, as 8 of 19 agreed, 10 disagreed, and 1 was neutral. P20 (Car), who agreed, noted that \emph{``The word decline is not explicitly mentioned''}. Yet P10 (Bike), who disagreed, said \emph{``The accept button is more highlighted than the reject button in almost all apps''}. P18 (Car), who strongly disagreed, still wanted clearer options: \emph{``Accept should be green and reject should be red''}. On the other hand, P7 (Bike) agreed but reported \emph{``No problems with the accept or reject buttons''}. The split in opinions could suggest drivers may have had issues recalling everything clearly.

\subsubsection{\textbf{Obstruction and the Cost of Declining}}

Participants noted that declining was not only smaller but also missing in many cases. The car bidding screen on Pathao showed only ``Accept'' and ``Counter offer'', with no visible way to decline, as evident in Figure~\ref{fig:overlapping-apps}. This fits obstruction~\cite{Gray10.1145/3613904.3642436} and the restrictive attribute, which removes a choice that should be available~\cite{Mathur10.1145/3411764}. Drivers further described similar barriers as P19 (Car) said, \emph{``Uber shows a cross to reject a trip, but Pathao doesn't have any option to reject at all. I need to wait the entire 30 seconds''}. Some Pathao screen samples we examined did show an option, which may differ depending on vehicle types or app versions. Participants said getting out of an accepted trip was a challenge. P14 (Bike) said, \emph{``Accepting is very easy, but if I decline, I have to provide a reason''}. P1 (CNG) said about canceling, ``We don't have any option to cancel. We can only transfer the call''.

Penalties raised the cost of declining further. 11 drivers described penalties for declining or canceling, such as fewer trip requests, dispatches from farther away, and lower ratings. P18 (Car) described, \emph{``They start showing fewer trips, show trips that are far away instead of close by, lower my rating.''} P20 (Car) also said \emph{``Cancellation drops my rating and it is a multi-stepped process.''}

\subsubsection{\textbf{What drivers Would Change}}
 16 of 19 participants wanted to see whether a discount applied, and 14 of 18 preferred the fare to be shown with the discount already applied, that is, the amount they would actually receive after a trip. P8 (Bike) requested at least a sign, \emph{``Even if the entire amount isn't shown, just show that there's a discount with an icon or something''}. P12 (CNG) wanted apps to \emph{``Clearly state discount and final payout''}. Others asked for clearer locations, a longer timer (Section~\ref{subsec:time-pressure}), larger buttons and fonts (P8, P11, P15) and color-coded options (P18). P2 (Bike) requested voice support, P16 (CNG) wanted elements that could be distinguished without text, and P18 (Car) and P19 (Car) wanted a standard fare instead of bidding.

Drivers also wanted transparency without needing extra steps. 17 of 19 preferred less information with one-tap acceptance over more information with several taps. Furthermore, 10 of 19 wanted one-tap acceptance for the convenience it provides, even if it led to unprofitable trips. Yet 15 of 19 were open to accepting a slower, multi-step screen if it assured full pay transparency, including 13 of the 17 who preferred one tap. Some strictly preferred one-tap, like P13 (Car) described: \emph{``Even at the cost of pay transparency I would avoid multiple taps. It introduces too much distraction and would increase the accident rate''}. But P14 was more open, saying \emph{``One tap is better, but being able to see detailed info, especially the fare breakdown, is beneficial for us and in such cases I would prefer multitap''}. P18 (Car) set a limit: \emph{``Multi-tap can include 2 taps at max, not more''}.

Participants expressed their desire to keep the control of choosing offers to themselves. 6 discussed automatic acceptance, and most viewed it as a loss of control. P20 (Car) remarked, it ``Hinders my autonomy'', and P13 (Car), who turned it off on Didi, said ``I do not want to auto-accept request of a passenger with a low rating. It directly violates my freedom.'' P18 (Car) wanted it specifically for trips starting near the current drop-off point. Overall, 13 of 19 preferred Uber, often because it was easier to understand. P1 commented, \emph{``Uber seems more easy to understand as a person with no exposure to formal education''}.

Many drivers doubted that their feedback would be heard by the platform authorities as 9 of 19 said the companies did not listen to driver feedback, although 14 had given feedback. 9 of 19 rated the way platforms show offers as exploitative, 4 were neutral and 6 rated it as fair. P20 (Car) shared, \emph{``When a passenger complains they ask us to come to their office but when we complain about a passenger they never penalize them.''} However, not every driver asked for change. P11 (Bike) felt that drivers should not ask platforms to show discounts, out of gratitude as they provide a way to earn a living.

\section{Discussion}
\subsection{From Blind to Blurry Acceptance}
Prior work has described the trip offer as a problem of information that drivers are not given. Uber drivers in the US had circa 15 seconds to accept a request without seeing where it was going or what the fare would be~\cite{rosenblat}, and in the US and the Netherlands drivers still could not see either of those things prior to accepting years later~\cite{ASHKROF2022103783}. Even when a pickup was visible, one driver could not make a decision in 12 seconds as to whether to go~\cite{kyung}, and more recent work has reported decision windows of under 10 seconds~\cite{rao}. Drivers have described these information asymmetries as a harm to their well-being~\cite{angie}. A review of 171 gig economy studies argued that platforms enact data inequality in real time~\cite{ziyi10.1145/3816984}, and lack of transparency is a major concern for drivers from Hyderabad to the US~\cite{rohit, rao}. Rao et al. define the lack of transparency as information that is missing, misleading or hard to access~\cite{rao}.

Our findings point to a particular manifestation of the issue. The apps in Dhaka show more information about trips than previously, but each one blurs a different aspect of the trip. Uber in 5 of 7 of its offers listed the pickup as only ``Dhaka Division'' (with or without a postcode), and 4 drivers reported that it only showed the full destination after they had accepted. Pathao did provide full addresses, though as P19 noted, \emph{``Pathao doesn't show any of these (distance and time)... I need to figure out everything myself.''} inDrive provided only short place names (sometimes without an area) and only showed the distance and time on the map. We refer to this as \textit{blurry acceptance}, where the driver accepts the trip on information which is present but is simply too vague or partial to be of any use in the few seconds they have. With 18 of our 20 drivers using more than one app (which is common among ride-hailing workers~\cite{sylvester2023multi}), they were also having to switch between these various forms of blurriness.

Blurry acceptance shifts the burden of having to find out onto the driver. Our participants were relying on rules of thumb, phoning the riders, checking the maps or canceling. One US driver would ask the rider which school or town they were going to~\cite{rao}, and women drivers in Ghana would just decline trips to areas they did not know~\cite{bukari2026lived}. Some drivers in other locations will just go and auto-accept every offer, even at a cost to their own safety~\cite{rao}. Safety is also an issue in Dhaka: P4 said he ``unknowingly accept[ed] rides'' into areas he would not go into, and nine drivers mentioned that they were worried about unsafe areas, much as the US drivers had \emph{``no idea where their destination is until they get in the car''} ~\cite{Almoqbel3359319}. The act of making the decision while driving is in itself a risk, as high workload can slow reaction times and impair hazard perception~\cite{Faidah04052026}. Low levels of literacy compound the issue: P1 could not read the card at all, the auto-rickshaw drivers in Bengaluru could only read the ride-hailing offers if they had print literacy~\cite{ahmed2016}, and low-literacy users were very much in favour of text-free designs~\cite{medhi2007}.

Penalties turn blurriness into pressure. Platforms have long linked rewards and access to acceptance rates~\cite{kyung, angie}, and deactivation is often arbitrary~\cite{fareshare2025}. Eleven of our drivers described penalties for declining or canceling. Combined with a short timer and our drivers' median time-pressure score of 67.5/100, the `accept' button becomes the only way of working out what a trip is like. Transparency on the offer card should therefore be judged on whether the driver can act on it within the time available, rather than simply on the presence of a field.

\subsection{The Offer Is Not the Trip in a Cash Economy}
Pay opacity in platform work is well documented. After one platform moved to a black-box pay model, 41\% of workers in one study received an unannounced pay cut~\cite{calacci2022}; Uber drivers are shown a base fare without knowing how it is calculated~\cite{Dubal2023Algorithmic}; and in Dhaka, an earlier study found that promotional discounts led to disputes between riders and drivers~\cite{KumarCSCW}. This work mostly concerns how much drivers earn in total and how pay is calculated.

Our findings point to a different kind of harm: the timing and nature of the money. On Pathao the discount did not appear at all on the offer or in-trip screens (0 of 9) and only ever appeared on the receipt (3 of 3). 14 of the 19 drivers could not tell whether a discount had applied and 10 had issues on discounted trips, most commonly receiving less cash than they had expected. As P8 put it: \emph{``I needed the entire fare in cash to refuel, but due to a discount I didn't get the full amount. The discount was credited to my [digital] wallet, but I still needed the cash to refuel.''} The wallet didn't help in this case as \emph{``I can't withdraw from the wallet unless a certain threshold amount has been reached.''} 8 drivers said that the discounts made their daily earnings completely unpredictable, just as automatic loan deductions did for the daily earnings of beauty gig workers in India~\cite{anwar2022}.

The damage is done by the very nature of the economy that these drivers operate in. Cash still accounted for 67.2\% of transaction value in Bangladesh in 2025~\cite{Saad2026Cash}, largely due to infrastructure constraints and low levels of digital literacy~\cite{pri2026}, with many people receiving digital payments only to then take them out as cash~\cite{Dewan2026Cashless}. Gig workers need access to cash on a daily basis~\cite{worldbank2026gig}. The Hyderabad drivers would take cash for their day to day expenses (fuel and food etc)~\cite{rohit}. The Dhaka drivers valued the immediate control over their money that cash gave them~\cite{alok}. In that context a wallet credit with a withdrawal threshold is not the same as the cash that the offer seemed to be promising.

In a cash economy, hiding the pay information on the offer card is actually a detriment to the cash drivers have in hand, not just to their total earnings. It also explains a pattern we see in the data. Drivers had a fairly high level of trust that the final payment would be in line with the offer (median 4 of 5), yet discount problems were very common as the total could be right while the cash collected still be short. Therefore, we believe the offer card should show the accurate breakdown, explicitly distinguishing the discount from the cash amount a driver will receive, not just the fare.

\subsection{Deceptive Design in Worker Interfaces}
Prior research on dark pattern has attributed what we saw on the offer screens. Unequal accept and decline options are a case of asymmetric design, and hiding the discount until the receipt is information hiding~\cite{Mathur10.1145/3411764}; in Gray et al.'s ontology these would fall into the category of interface interference and hidden costs~\cite{Gray10.1145/3613904.3642436}. Uber and Pathao did not use the clear label for its decline option and inDrive used a light-grey 'Close' button at the bottom of their white offer card (Table~\ref{tab:offer-screen-mapping}). These are clearly designs which work on users: removing the 'reject all' button from the first page of a consent pop-up led to a 22-23pp increase in consent~\cite{OECD2022_dark_patterns} and requiring people to go through extra steps to reject a service was one of the most effective dark patterns ~\cite{luguri2021}. Drivers were also very much aware of the manipulation. P6 said 'I feel all apps want to trick me' and in one survey 79.3\% of users said they felt the apps were designed to manipulate them ~\cite{gray2021} and is also what drivers in the US reported feeling often ~\cite{Dubal2023Algorithmic}.

Worker screens are very different to consumer screens in the way that the terms apply. A shopper can just walk away from a site, a driver with a low acceptance rate is at risk of having their review or indeed being deactivated~\cite{kyung} and employer nudges are in a far more affecting position than consumer nudges~\cite{rosenblat}. The timer is also different. On a worker screen the timer is real, it's a timer that reflects a real need as there's a rider waiting. In one experiment countdown timers on their own did not lead to a significant increase in purchases~\cite{luguri2021}. We therefore do not consider the timer on its own to be a dark pattern. The dark pattern emerges when you have a short timer in conjunction with hidden information and an unequal choice so that accepting is the only quick option. Usability work on choice mechanisms identifies the ability to reverse a decision as part of a usable choice~\cite{habib281228}. Our drivers however could only reverse an accepted trip by canceling and 11 of them in fact linked that to penalties.

The patterns we see in the consumer interface are mirrored on the worker offer screen, though the damage they do is contingent on the cost of refusal which the consumer interface does not reflect. Moreover, the patterns differed by app and the extent to which drivers felt that declining was harder was split in a way that matched these differences (8 agreed, 10 disagreed). Dark patterns are known to vary between the web and mobile versions of the same service~\cite{Gunawan10.1145}; our results suggest that the differences between apps is just as important for workers who will typically be using several at the same time.

\subsection{Design Implications}

Our findings point to three changes to the offer cards, based on what drivers asked for; each is already partly in place on at least one of the apps.

\subsubsection{\textbf{Glanceable, Breakdown-Aware Offer Cards}}

Proposed guidelines in the US for phones used whilst driving recommend that tasks be possible with glances of no more than 2 seconds each and no more than 12 seconds away from the road in total~\cite{nhtsa2016}. An offer card on a moving motorcycle or CNG would need to meet a similar standard. Our drivers' shortlist provides a starting point: fare, pickup location and distance, and drop-off, all on the first screen with no need to tap or scroll. Drivers would look at the fare first, but the pickup was the field they most often wanted made prominent, so it should be a named area with a distance not a postcode. Uber already shows the distance, and Pathao shows the full address. As drivers were split between map and text, a card could include a short line of text alongside a small map.

In a cash economy, the card should also show the cash the driver will get on the spot. The main figure should be the cash to collect from the rider after any discount, with the discount and the amount going to the wallet in smaller type. P8 recommended at least an icon indicating when a discount applies. Uber's ``Cash payment'' label on every offer shows that payment details can fit on the card. Given that 17 of the 19 drivers preferred less information with one tap, the cash figure should replace the gross fare rather than add another field.

Cards should also work for drivers who cannot read them. In a study of mobile banking, no low-literacy participant could complete a transaction via a text interface; 72\% could via a spoken dialogue interface and all could via a graphical interface~\cite{medhi2011}. Large numbers, icons and colours, as P16 suggested, would allow CNG drivers to judge an offer without having to read it. Passenger information is another area that requires more thought. Some drivers asked to see the passenger's photo or gender for safety reasons. In the US, drivers who discriminated did so by cancelling on Uber, where names and photos appeared only after accepting, and by declining on Lyft, where they appeared before~\cite{ge2016}. Safety cues that do not reveal identity (e.g., a verified account, number of past trips) may be a better approach for drivers.

\subsubsection{\textbf{Equal Accept and Decline Options}}

Accepting and declining should look and behave the same. The decline button should be as large as the accept button, positioned alongside it, and labelled ``Decline'' or ``Cancel'' (in both Bangla and English) rather than shown as a small X. This is also a safety issue. A review of in-vehicle interfaces notes that larger touch buttons lead to a lower visual load on the driver~\cite{electronics13132563}, so a small X is more visually demanding for a driver than a full-width button. Declining should not require a reason (P14), nor should it require the timer to expire (P19).

Equal options matter even if drivers were split on whether declining was the harder option (8 said it was, 10 said it was not), and some who said it was not still described a more prominent accept button. In a study of mobile apps, 55\% of the participants failed to detect the presence of dark patterns in an app that did contain them~\cite{Geronimo10.1145}, so a fair design would not be predicated on the driver being able to see the difference. Platforms could also provide a short window in which to undo an accepted trip with no penalty, thus giving drivers some degree of outcome control, which would make the decision feel fairer~\cite{lee2019}. They could also make very clear how declining a trip would affect a driver's acceptance rate, since 11 drivers linked declining or cancelling to penalties.

\subsubsection{\textbf{Designing for Drivers on the Move}}

A card that has to be read is very difficult to use if the phone is out of sight. Five of the eight motorbike riders had the phone in a pocket at least some of the time. Four of the car drivers kept it by the handbrake, gearbox or door. Two of the CNG drivers pulled over to read the offers (P5, P16). The proposed US guidelines describe a Driver Mode, a simplified interface for the phone while driving that is ideally turned on automatically~\cite{nhtsa2016}. A driver mode for offers could simply read out the cash amount, the pickup and the drop-off, and have two big buttons. P2 asked for this kind of voice support. Speech is not free of distraction~\cite{electronics13132563}, and in the banking study, spoken dialogue was faster for those who understood it but was completed less often than the graphical interface~\cite{medhi2011}. Speech should therefore be used to support the visual card rather than replace it.

Timing is important too. In-car systems can manage the timing of information delivery when the driver is busy. One study was able to detect driver interruptibility on a second-by-second basis with 94\% accuracy~\cite{kim2015}. Offer apps could similarly hold the offer during a turn or in heavy traffic, or give a longer timer whilst the vehicle is in motion, as five of the drivers requested. Drivers were split on the desirability of offers during the trip, with 10 of the 18 wanting them only once the trip was complete and P12 wanting them to avoid the wait. That should be the driver's choice. Allowing drivers to set their preferences before the trip (e.g., a regular route, as P10 suggested) would also reduce the number of offers they have to assess whilst in motion.

\section{Limitations and Future Work}
Our sample was 20 drivers (all male, with 19 working in Dhaka), so the figures we report apply to this group rather than drivers in general. The data are self-reported and from their recall without any live walkthrough. There is, of course, the potential for participants to be influenced by what they think the researchers want to hear~\cite{dell2208589}, and some meaning may have been lost in translation from Bangla~\cite{vanNes2010} (both authors checked each translation). The walkthrough we used consisted of screenshots with no dates or app versions and was limited to everyday use of the app~\cite{light2018walkthrough}, so other versions and screens (e.g., penalty warnings, wallet withdrawals) may differ. Future work could involve testing glanceable, breakdown-aware offer cards with drivers, measuring discount losses from drivers' own receipts, and including women drivers and other cash-based markets.

\section{Conclusion}
Drivers in Dhaka often have only a few seconds to accept or turn down a trip, and many make that call while driving. We interviewed 20 drivers and walked through 23 offer screens from Uber, Pathao and inDrive. Drivers found evaluating offers demanding, with a median workload of 62 out of 100, and rated effort highest. No app showed the whole trip clearly: Uber often gave the location as little more than a postcode, and Pathao kept the rider's discount off the card until the receipt. With a countdown running, drivers accepted trips they could not properly judge, and some learned only at the end that they would get less cash than the card suggested. On every app, accepting was the more prominent option, and drivers said declining could cost them future trips. To summarize, drivers want the discount and the cash in hand to be explicitly displayed, have enough time to make a decision and declining to be as easy as accepting. These are small changes, but for drivers who live on daily cash, they have great impacts.

\bibliographystyle{ACM-Reference-Format}
\bibliography{pressured-to-accept}

@inproceedings{kim2015,
author = {Kim, SeungJun and Chun, Jaemin and Dey, Anind K.},
title = {Sensors Know When to Interrupt You in the Car: Detecting Driver Interruptibility Through Monitoring of Peripheral Interactions},
year = {2015},
isbn = {9781450331456},
publisher = {Association for Computing Machinery},
address = {New York, NY, USA},
url = {https://doi.org/10.1145/2702123.2702409},
doi = {10.1145/2702123.2702409},
booktitle = {Proceedings of the 33rd Annual ACM Conference on Human Factors in Computing Systems},
pages = {487–496},
numpages = {10},
location = {Seoul, Republic of Korea},
series = {CHI '15}
}

@article{lee2019,
author = {Lee, Min Kyung and Jain, Anuraag and Cha, Hea Jin and Ojha, Shashank and Kusbit, Daniel},
title = {Procedural Justice in Algorithmic Fairness: Leveraging Transparency and Outcome Control for Fair Algorithmic Mediation},
year = {2019},
issue_date = {November 2019},
publisher = {Association for Computing Machinery},
address = {New York, NY, USA},
volume = {3},
number = {CSCW},
url = {https://doi.org/10.1145/3359284},
doi = {10.1145/3359284},
journal = {Proc. ACM Hum.-Comput. Interact.},
month = nov,
articleno = {182},
numpages = {26}
}

@TECHREPORT{ge2016,
title = {Racial and Gender Discrimination in Transportation Network Companies},
author = {Ge, Yanbo and Knittel, Christopher and MacKenzie, Don and Zoepf, Stephen},
year = {2016},
institution = {National Bureau of Economic Research, Inc},
type = {NBER Working Papers},
number = {22776},
url = {https://EconPapers.repec.org/RePEc:nbr:nberwo:22776}
}

@article{medhi2011,
author = {Medhi, Indrani and Patnaik, Somani and Brunskill, Emma and Gautama, S.N. Nagasena and Thies, William and Toyama, Kentaro},
title = {Designing mobile interfaces for novice and low-literacy users},
year = {2011},
issue_date = {April 2011},
publisher = {Association for Computing Machinery},
address = {New York, NY, USA},
volume = {18},
number = {1},
issn = {1073-0516},
url = {https://doi.org/10.1145/1959022.1959024},
doi = {10.1145/1959022.1959024},
journal = {ACM Trans. Comput.-Hum. Interact.},
month = may,
articleno = {2},
numpages = {28}
}

@misc{nhtsa2016,
  author       = {{National Highway Traffic Safety Administration}},
  title        = {Visual-Manual NHTSA Driver Distraction Guidelines for Portable and Aftermarket Devices},
  year         = {2016},
  month        = dec,
  howpublished = {Federal Register, Vol. 81, No. 233, pp. 87656--87683},
  note         = {Docket No. NHTSA-2013-0137, Document No. 2016-29051},
  url          = {https://www.federalregister.gov/documents/2016/12/05/2016-29051/visual-manual-nhtsa-driver-distraction-guidelines-for-portable-and-aftermarket-devices}
}

@inproceedings {habib281228,
author = {Hana Habib and Lorrie Faith Cranor},
title = {Evaluating the Usability of Privacy Choice Mechanisms},
booktitle = {Eighteenth Symposium on Usable Privacy and Security (SOUPS 2022)},
year = {2022},
isbn = {978-1-939133-30-4},
address = {Boston, MA},
pages = {273--289},
url = {https://www.usenix.org/conference/soups2022/presentation/habib},
publisher = {USENIX Association},
month = aug
}

@article{gray2021,
author = {Gray, Colin M. and Chen, Jingle and Chivukula, Shruthi Sai and Qu, Liyang},
title = {End User Accounts of Dark Patterns as Felt Manipulation},
year = {2021},
issue_date = {October 2021},
publisher = {Association for Computing Machinery},
address = {New York, NY, USA},
volume = {5},
number = {CSCW2},
url = {https://doi.org/10.1145/3479516},
doi = {10.1145/3479516},
journal = {Proc. ACM Hum.-Comput. Interact.},
month = oct,
articleno = {372},
numpages = {25}
}

@article{luguri2021,
    author = {Luguri, Jamie and Strahilevitz, Lior Jacob},
    title = {Shining a Light on Dark Patterns},
    journal = {Journal of Legal Analysis},
    volume = {13},
    number = {1},
    pages = {43-109},
    year = {2021},
    month = {01},
    issn = {2161-7201},
    doi = {10.1093/jla/laaa006},
    url = {https://doi.org/10.1093/jla/laaa006}
}

@techreport{OECD2022_dark_patterns,
  author      = {{OECD}},
  title       = {Dark commercial patterns},
  institution = {OECD Publishing},
  address     = {Paris},
  year        = {2022},
  type        = {OECD Digital Economy Papers},
  number      = {336},
  doi         = {10.1787/44f5e846-en}
}

@techreport{worldbank2026gig,
  author      = {{World Bank}},
  title       = {The Gig Economy and Digital Fast Payments: Technical Note},
  institution = {World Bank},
  address     = {Washington, DC},
  year        = {2026},
  month       = may,
  type        = {Technical Note},
  doi         = {10.1596/44987},
  url         = {https://hdl.handle.net/10986/44987}
}

@article{pri2026,
  author       = {{Star Business Report}},
  title        = {Bangladesh remains cash-heavy despite digital gains: PRI},
  journal      = {The Daily Star},
  year         = {2026},
  month        = jan,
  day          = {9},
  url          = {https://www.thedailystar.net/news/bangladesh-remains-cash-heavy-despite-digital-gains-pri-4076626},
  urldate      = {2026-12-08}
}

@article{anwar2022,
author = {Anjali Anwar, Ira and Thomas, Michaelanne and Toyama, Kentaro and Hui, Julie},
title = {Gig Platforms as Faux Infrastructure: A Case Study of Women Beauty Workers in India},
year = {2022},
issue_date = {November 2022},
publisher = {Association for Computing Machinery},
address = {New York, NY, USA},
volume = {6},
number = {CSCW2},
url = {https://doi.org/10.1145/3555134},
doi = {10.1145/3555134},
journal = {Proc. ACM Hum.-Comput. Interact.},
month = nov,
articleno = {409},
numpages = {25}
}

@article{calacci2022,
author = {Calacci, Dan and Pentland, Alex},
title = {Bargaining with the Black-Box: Designing and Deploying Worker-Centric Tools to Audit Algorithmic Management},
year = {2022},
issue_date = {November 2022},
publisher = {Association for Computing Machinery},
address = {New York, NY, USA},
volume = {6},
number = {CSCW2},
url = {https://doi.org/10.1145/3570601},
doi = {10.1145/3570601},
journal = {Proc. ACM Hum.-Comput. Interact.},
month = nov,
articleno = {428},
numpages = {24}
}

@article{fareshare2025,
author = {Nagaraj Rao, Varun and Dalal, Samantha and Schwartz, Andrew and Liaqat, Amna and Calacci, Dana and Monroy-Hern{\'a}ndez, Andr{\'e}s},
title = {FareShare: A Tool for Labor Organizers to Estimate Lost Wages and Contest Arbitrary AI and Algorithmic Deactivations},
year = {2026},
issue_date = {April 2026},
publisher = {Association for Computing Machinery},
address = {New York, NY, USA},
volume = {10},
number = {2},
url = {https://doi.org/10.1145/3788052},
doi = {10.1145/3788052},
journal = {Proc. ACM Hum.-Comput. Interact.},
month = may,
articleno = {CSCW016},
numpages = {32}
}

@article{medhi2007,
author = {Medhi, Indrani and Sagar, Aman and Toyama, Kentaro},
title = {Text-free user interfaces for illiterate and semiliterate users},
year = {2007},
issue_date = {Fall 2007},
publisher = {MIT Press},
address = {Cambridge, MA, USA},
volume = {4},
number = {1},
issn = {1544-7529},
url = {https://doi.org/10.1162/itid.2007.4.1.37},
doi = {10.1162/itid.2007.4.1.37},
journal = {Inf. Technol. Int. Dev.},
month = oct,
pages = {37–50},
numpages = {14}
}

@inproceedings{ahmed2016,
author = {Ahmed, Syed Ishtiaque and Bidwell, Nicola J. and Zade, Himanshu and Muralidhar, Srihari H. and Dhareshwar, Anupama and Karachiwala, Baneen and Tandong, Cedrick N. and O'Neill, Jacki},
title = {Peer-to-peer in the Workplace: A View from the Road},
year = {2016},
isbn = {9781450333627},
publisher = {Association for Computing Machinery},
address = {New York, NY, USA},
url = {https://doi.org/10.1145/2858036.2858393},
doi = {10.1145/2858036.2858393},
booktitle = {Proceedings of the 2016 CHI Conference on Human Factors in Computing Systems},
pages = {5063–5075},
numpages = {13},
location = {San Jose, California, USA},
series = {CHI '16}
}

@article{Almoqbel3359319,
author = {Almoqbel, Mashael Yousef and Wohn, Donghee Yvette},
title = {Individual and Collaborative Behaviors of Rideshare Drivers in Protecting their Safety},
year = {2019},
issue_date = {November 2019},
publisher = {Association for Computing Machinery},
address = {New York, NY, USA},
volume = {3},
number = {CSCW},
url = {https://doi.org/10.1145/3359319},
doi = {10.1145/3359319},
journal = {Proc. ACM Hum.-Comput. Interact.},
month = nov,
articleno = {217},
numpages = {21}
}

@techreport{sylvester2023multi,
  author      = {Sylvester, Lilian and Mwakatumbula, Hilda and Jahari, Cornel and Arubayi, Daniel},
  title       = {The Multi-Apping Dilemma: Safety and Earnings among Tanzanian Platform Workers},
  institution = {REPOA (Research on Poverty Alleviation)},
  year        = {2023},
  month       = {December},
  type        = {Policy Brief},
  number      = {PB 24/2023},
  address     = {Dar es Salaam, Tanzania},
  url         = {https://repoa.or.tz/publications/the-multi-apping-dilemma-safety-and-earnings-among-tanzanian-platform-workers}
}

@article{McDonald3359174,
author = {McDonald, Nora and Schoenebeck, Sarita and Forte, Andrea},
title = {Reliability and Inter-rater Reliability in Qualitative Research: Norms and Guidelines for CSCW and HCI Practice},
year = {2019},
issue_date = {November 2019},
publisher = {Association for Computing Machinery},
address = {New York, NY, USA},
volume = {3},
number = {CSCW},
url = {https://doi.org/10.1145/3359174},
doi = {10.1145/3359174},
journal = {Proc. ACM Hum.-Comput. Interact.},
month = nov,
articleno = {72},
numpages = {23}
}

@inproceedings{dai-etal-2023-llm,
    title = "{LLM}-in-the-loop: Leveraging Large Language Model for Thematic Analysis",
    author = "Dai, Shih-Chieh  and
      Xiong, Aiping  and
      Ku, Lun-Wei",
    editor = "Bouamor, Houda  and
      Pino, Juan  and
      Bali, Kalika",
    booktitle = "Findings of the {A}ssociation for {C}omputational {L}inguistics: {EMNLP} 2023",
    month = dec,
    year = "2023",
    address = "Singapore",
    publisher = "Association for Computational Linguistics",
    url = "https://aclanthology.org/2023.findings-emnlp.669/",
    doi = "10.18653/v1/2023.findings-emnlp.669",
    pages = "9993--10001"
}

@article{Braun01012006,
author = {Braun, Virginia and Clarke, Victoria},
title = {Using thematic analysis in psychology},
journal = {Qualitative Research in Psychology},
volume = {3},
number = {2},
pages = {77--101},
year = {2006},
publisher = {Routledge},
doi = {10.1191/1478088706qp063oa},
URL = {     
        https://doi.org/10.1191/1478088706qp063oa
}
}

@article{vanNes2010,
  author  = {van Nes, Fenna and Abma, Tineke and Jonsson, Hans and Deeg, Dorly},
  title   = {Language differences in qualitative research: is meaning lost in translation?},
  journal = {European Journal of Ageing},
  year    = {2010},
  month   = dec,
  volume  = {7},
  number  = {4},
  pages   = {313--316},
  doi     = {10.1007/s10433-010-0168-y},
  pmid    = {21212820},
  pmcid   = {PMC2995873}
}

@inproceedings{Gray10.1145/3613904.3642436,
author = {Gray, Colin M. and Santos, Cristiana Teixeira and Bielova, Nataliia and Mildner, Thomas},
title = {An Ontology of Dark Patterns Knowledge: Foundations, Definitions, and a Pathway for Shared Knowledge-Building},
year = {2024},
isbn = {9798400703300},
publisher = {Association for Computing Machinery},
address = {New York, NY, USA},
url = {https://doi.org/10.1145/3613904.3642436},
doi = {10.1145/3613904.3642436},
booktitle = {Proceedings of the 2024 CHI Conference on Human Factors in Computing Systems},
articleno = {289},
numpages = {22},
location = {Honolulu, HI, USA},
series = {CHI '24}
}

@article{light2018walkthrough,
  author = {Light, Ben and Burgess, Jean and Duguay, Stefanie},
  title = {The walkthrough method: An approach to the study of apps},
  year = {2018},
  journal = {New Media \& Society},
  volume = {20},
  number = {3},
  pages = {881--900},
  issn = {1461-4448},
  publisher = {SAGE Publications},
  url = {https://doi.org/10.1177/1461444816675438},
  doi = {10.1177/1461444816675438}
}

@inproceedings{dell2208589,
author = {Dell, Nicola and Vaidyanathan, Vidya and Medhi, Indrani and Cutrell, Edward and Thies, William},
title = {"Yours is better!": participant response bias in HCI},
year = {2012},
isbn = {9781450310154},
publisher = {Association for Computing Machinery},
address = {New York, NY, USA},
url = {https://doi.org/10.1145/2207676.2208589},
doi = {10.1145/2207676.2208589},
booktitle = {Proceedings of the SIGCHI Conference on Human Factors in Computing Systems},
pages = {1321–1330},
numpages = {10},
location = {Austin, Texas, USA},
series = {CHI '12}
}

@article{HART1988139,
author = {Sandra G. Hart},
title ={Nasa-Task Load Index (NASA-TLX); 20 Years Later},

journal = {Proceedings of the Human Factors and Ergonomics Society Annual Meeting},
volume = {50},
number = {9},
pages = {904-908},
year = {2006},
doi = {10.1177/154193120605000909},
URL = {
        https://doi.org/10.1177/154193120605000909  
}
}

@article{bukari2026lived,
  title = {Lived experiences of female ride hailing drivers and the dynamics of opportunity and risk in Ghana},
  volume = {4},
  url = {https://doi.org/10.1007/s44282-026-00425-3},
  DOI = {10.1007/s44282-026-00425-3},
  number = {81},
  journal = {Discover Global Society},
  publisher = {Springer Nature},
  author = {Bukari, Shaibu and Miine, Licarion Kunwedomo},
  year = {2026},
  month = May
}

@article{Gunawan10.1145,
author = {Gunawan, Johanna and Pradeep, Amogh and Choffnes, David and Hartzog, Woodrow and Wilson, Christo},
title = {A Comparative Study of Dark Patterns Across Web and Mobile Modalities},
year = {2021},
issue_date = {October 2021},
publisher = {Association for Computing Machinery},
address = {New York, NY, USA},
volume = {5},
number = {CSCW2},
url = {https://doi.org/10.1145/3479521},
doi = {10.1145/3479521},
journal = {Proc. ACM Hum.-Comput. Interact.},
month = oct,
articleno = {377},
numpages = {29}
}

@article{pradeep2025gig,
  title = {Gig Work at What Cost? Exploring Privacy Risks of Gig Work Platform Participation in the U.S.},
  volume = {2025},
  ISSN = {2299-0984},
  url = {http://dx.doi.org/10.56553/popets-2025-0027},
  DOI = {10.56553/popets-2025-0027},
  number = {1},
  journal = {Proceedings on Privacy Enhancing Technologies},
  publisher = {Privacy Enhancing Technologies Symposium Advisory Board},
  author = {Pradeep,  Amogh and Gunawan,  Johanna and Feal,  Álvaro and Hartzog,  Woodrow and Choffnes,  David},
  year = {2025},
  month = Jan,
  pages = {491–510}
}

@inproceedings{Geronimo10.1145,
author = {Di Geronimo, Linda and Braz, Larissa and Fregnan, Enrico and Palomba, Fabio and Bacchelli, Alberto},
title = {UI Dark Patterns and Where to Find Them: A Study on Mobile Applications and User Perception},
year = {2020},
isbn = {9781450367080},
publisher = {Association for Computing Machinery},
address = {New York, NY, USA},
url = {https://doi.org/10.1145/3313831.3376600},
doi = {10.1145/3313831.3376600},
booktitle = {Proceedings of the 2020 CHI Conference on Human Factors in Computing Systems},
pages = {1–14},
numpages = {14},
location = {Honolulu, HI, USA},
series = {CHI '20}
}

@inproceedings{Mathur10.1145/3411764,
author = {Mathur, Arunesh and Kshirsagar, Mihir and Mayer, Jonathan},
title = {What Makes a Dark Pattern... Dark? Design Attributes, Normative Considerations, and Measurement Methods},
year = {2021},
isbn = {9781450380966},
publisher = {Association for Computing Machinery},
address = {New York, NY, USA},
url = {https://doi.org/10.1145/3411764.3445610},
doi = {10.1145/3411764.3445610},
booktitle = {Proceedings of the 2021 CHI Conference on Human Factors in Computing Systems},
articleno = {360},
numpages = {18},
location = {Yokohama, Japan},
series = {CHI '21}
}

@article{Mathur10.1145,
author = {Mathur, Arunesh and Acar, Gunes and Friedman, Michael J. and Lucherini, Eli and Mayer, Jonathan and Chetty, Marshini and Narayanan, Arvind},
title = {Dark Patterns at Scale: Findings from a Crawl of 11K Shopping Websites},
year = {2019},
issue_date = {November 2019},
publisher = {Association for Computing Machinery},
address = {New York, NY, USA},
volume = {3},
number = {CSCW},
url = {https://doi.org/10.1145/3359183},
doi = {10.1145/3359183},
journal = {Proc. ACM Hum.-Comput. Interact.},
month = nov,
articleno = {81},
numpages = {32}
}

@inproceedings{ramesh,
author = {Ramesh, Divya and Henning, Caitlin and Escher, Nel and Zhu, Haiyi and Lee, Min Kyung and Banovic, Nikola},
title = {Ludification as a Lens for Algorithmic Management: A Case Study of Gig-Workers’ Experiences of Ambiguity in Instacart Work},
year = {2023},
isbn = {9781450398930},
publisher = {Association for Computing Machinery},
address = {New York, NY, USA},
url = {https://doi.org/10.1145/3563657.3596004},
doi = {10.1145/3563657.3596004},
booktitle = {Proceedings of the 2023 ACM Designing Interactive Systems Conference},
pages = {638–651},
numpages = {14},
location = {Pittsburgh, PA, USA},
series = {DIS '23}
}

@article{taylor2023next,
  author  = {Taylor, Kathryn},
  title   = {The Next Round of Dark Patterns Laws Should Address Algorithmic Wage Discrimination},
  journal = {N.Y.U. Journal of Legislation \& Public Policy Quorum},
  year    = {2023},
  month   = {feb},
  day     = {7},
  url     = {https://nyujlpp.org/quorum/taylor-dark-patterns-laws/}
}

@article{Ashique10.1145,
author = {Thuppilikkat, Ashique Ali and Dhar, Dipsita and Chandra, Priyank},
title = {Union Makes Us Strong: Space, Technology, and On-Demand Ridesourcing Digital Labour Platforms},
year = {2024},
issue_date = {November 2024},
publisher = {Association for Computing Machinery},
address = {New York, NY, USA},
volume = {8},
number = {CSCW2},
url = {https://doi.org/10.1145/3687002},
doi = {10.1145/3687002},
journal = {Proc. ACM Hum.-Comput. Interact.},
month = nov,
articleno = {463},
numpages = {36}
}

@article{ASHKROF2022103783,
title = {Ride acceptance behaviour of ride-sourcing drivers},
journal = {Transportation Research Part C: Emerging Technologies},
volume = {142},
pages = {103783},
year = {2022},
issn = {0968-090X},
doi = {https://doi.org/10.1016/j.trc.2022.103783},
url = {https://www.sciencedirect.com/science/article/pii/S0968090X22002121},
author = {Peyman Ashkrof and Gonçalo {Homem de Almeida Correia} and Oded Cats and Bart {van Arem}}
}

@article{lata10.1177,
author = {Lutfun Nahar Lata},
title ={Algorithmic control and resistance in the gig economy: A case of Uber drivers in Dhaka},
journal = {The Sociological Review},
volume = {73},
number = {6},
pages = {1499-1516},
year = {2025},
doi = {10.1177/00380261251335371},
URL = {https://doi.org/10.1177/00380261251335371}
}

@article{ziyi10.1145/3816984,
author = {Wang, Ziyi and Xiao, Sheng and Bie, Jiajun and Zou, Xiaowei and Yao, Teshu and Huang, Zimo},
title = {Platform Power and Worker Agency: A Socio-Technical Review of the Gig Economy},
year = {2026},
issue_date = {October 2026},
publisher = {Association for Computing Machinery},
address = {New York, NY, USA},
volume = {10},
number = {6},
url = {https://doi.org/10.1145/3816984},
doi = {10.1145/3816984},
journal = {Proc. ACM Hum.-Comput. Interact.},
month = sep,
articleno = {CSCW136},
numpages = {39}
}

@article{Dubal2023Algorithmic,
  author  = {Dubal, Veena},
  title   = {On Algorithmic Wage Discrimination},
  journal = {Columbia Law Review},
  volume  = {123},
  number  = {7},
  year    = {2023},
  url     = {https://columbialawreview.org/content/on-algorithmic-wage-discrimination/},
  note    = {Accessed: 2026-12-07}
}

@Article{electronics13132563,
AUTHOR = {Krstačić, Rafael and Žužić, Alesandro and Orehovački, Tihomir},
TITLE = {Safety Aspects of In-Vehicle Infotainment Systems: A Systematic Literature Review from 2012 to 2023},
JOURNAL = {Electronics},
VOLUME = {13},
YEAR = {2024},
NUMBER = {13},
ARTICLE-NUMBER = {2563},
URL = {https://www.mdpi.com/2079-9292/13/13/2563},
ISSN = {2079-9292},
DOI = {10.3390/electronics13132563}
}

@article{Prabaswari_2020,
doi = {10.1088/1757-899X/722/1/012008},
url = {https://doi.org/10.1088/1757-899X/722/1/012008},
year = {2020},
month = {jan},
publisher = {IOP Publishing},
volume = {722},
number = {1},
pages = {012008},
author = {Prabaswari, A D and Hamid, A N and Purnomo, H},
title = {The mental workload analysis of gojek drivers},
journal = {IOP Conference Series: Materials Science and Engineering}
}

@article{Kusmasari, title={Measurement of Physical and Mental Workload in Onlline Ojek Drivers: A Case Study in Serang City}, journal={International Journal of Disabilities Sports and Health Sciences}, volume={7}, pages={655–662}, year={2024}, DOI={10.33438/ijdshs.1409225}, url={https://izlik.org/JA97DD87ZR}, author={Kusmasari, Wyke and Mahirah, Alifia and Nalhadi, Ahmad}, number={3}
}

@article{Faidah04052026,
author = {Faidah, Uyun Nadzirotul and Maulana, Irfan and Efranto, Remba Yanuar},
title = {Driver mental workload measurement trends and cognitive impacts: a literature review},
journal = {Theoretical Issues in Ergonomics Science},
volume = {27},
number = {3},
pages = {243--258},
year = {2026},
publisher = {Taylor \& Francis},
doi = {10.1080/1463922X.2025.2608063},
URL = {https://doi.org/10.1080/1463922X.2025.2608063}
}

@inproceedings{angie,
author = {Zhang, Angie and Boltz, Alexander and Wang, Chun Wei and Lee, Min Kyung},
title = {Algorithmic Management Reimagined For Workers and By Workers: Centering Worker Well-Being in Gig Work},
year = {2022},
isbn = {9781450391573},
publisher = {Association for Computing Machinery},
address = {New York, NY, USA},
url = {https://doi.org/10.1145/3491102.3501866},
doi = {10.1145/3491102.3501866},
booktitle = {Proceedings of the 2022 CHI Conference on Human Factors in Computing Systems},
articleno = {14},
numpages = {20},
location = {New Orleans, LA, USA},
series = {CHI '22}
}

@article{rao,
author = {Nagaraj Rao, Varun and Dalal, Samantha and Agarwal, Eesha and Calacci, Dana and Monroy-Hern{\'a}ndez, Andr{\'e}s},
title = {Rideshare Transparency: Translating Gig Worker Insights on AI Platform Design to Policy},
year = {2025},
issue_date = {May 2025},
publisher = {Association for Computing Machinery},
address = {New York, NY, USA},
volume = {9},
number = {2},
url = {https://doi.org/10.1145/3711059},
doi = {10.1145/3711059},
journal = {Proc. ACM Hum.-Comput. Interact.},
month = may,
articleno = {CSCW161},
numpages = {49}
}

@inproceedings{kyung,
author = {Lee, Min Kyung and Kusbit, Daniel and Metsky, Evan and Dabbish, Laura},
title = {Working with Machines: The Impact of Algorithmic and Data-Driven Management on Human Workers},
year = {2015},
isbn = {9781450331456},
publisher = {Association for Computing Machinery},
address = {New York, NY, USA},
url = {https://doi.org/10.1145/2702123.2702548},
doi = {10.1145/2702123.2702548},
booktitle = {Proceedings of the 33rd Annual ACM Conference on Human Factors in Computing Systems},
pages = {1603–1612},
numpages = {10},
location = {Seoul, Republic of Korea},
series = {CHI '15}
}

@article{rosenblat,
author = {Rosenblat, Alex and Stark, Luke},
year = {2016},
month = {07},
pages = {3758–3784},
title = {Algorithmic Labor and Information Asymmetries: A Case Study of Uber’s Drivers},
volume = {10},
journal = {International Journal of Communication}
}

@article{rohit,
author = {Rohit, S Sai and Devnoor, Anish and Chakraborty, Dipanjan},
title = {Between Autonomy and Algorithms: The Informal IT Tactics of Hyderabad's Cab Drivers},
year = {2025},
issue_date = {November 2025},
publisher = {Association for Computing Machinery},
address = {New York, NY, USA},
volume = {9},
number = {7},
url = {https://doi.org/10.1145/3757557},
doi = {10.1145/3757557},
journal = {Proc. ACM Hum.-Comput. Interact.},
month = oct,
articleno = {CSCW376},
numpages = {23}
}

@article{sehrawat,
author = {Sehrawat, Ujjwal and sawhney, namit and Yeleswarapu, Tejaswini and Rangaswamy, Nimmi},
title = {The Everyday HCI of Uber Drivers in India: A Developing Country Perspective},
year = {2021},
issue_date = {October 2021},
publisher = {Association for Computing Machinery},
address = {New York, NY, USA},
volume = {5},
number = {CSCW2},
url = {https://doi.org/10.1145/3479568},
doi = {10.1145/3479568},
journal = {Proc. ACM Hum.-Comput. Interact.},
month = oct,
articleno = {424},
numpages = {22}
}

@inproceedings{alok,
author = {Alok, Aditto Baidya and Sakib, Hasibul and Ullah, Shamsil Arafin and Huq, Fardin and Ghosh, Riya and Mondal, Joyanta Jyoti and Sakif, Md. Sadiqul Islam and Noor, Jannatun},
title = {‘Khep’: Exploring Factors that Influence The Preference of Contractual Rides to Ride-Sharing Apps in Bangladesh},
year = {2023},
isbn = {9798400701498},
publisher = {Association for Computing Machinery},
address = {New York, NY, USA},
url = {https://doi.org/10.1145/3588001.3609361},
doi = {10.1145/3588001.3609361},
booktitle = {Proceedings of the 6th ACM SIGCAS/SIGCHI Conference on Computing and Sustainable Societies},
pages = {43–53},
numpages = {11},
location = {Cape Town, South Africa},
series = {COMPASS '23}
}

@misc{Saad2026Cash,
  author       = {Saad, ASM},
  title        = {Cash still accounts for 67.2\% of transactions in {Bangladesh} despite cashless push},
  howpublished = {\textit{The Business Standard}},
  month        = jun,
  year         = {2026},
  note         = {Available at: \url{https://www.tbsnews.net/economy/cash-still-accounts-672-transactions-bangladesh-despite-cashless-push-1464221} (Accessed: 2026-12-06)}
}

@misc{Dewan2026Cashless,
  author       = {Dewan, Abdullah A. and Kibria, Asjadul},
  title        = {{Bangladesh's} Cashless Economy: Paradox of Employment, Tax Evasion and Corruption},
  howpublished = {\textit{The Financial Express} (Opinion)},
  month        = jul,
  year         = {2026},
  note         = {Available at: \url{https://thefinancialexpress.com.bd/views/bangladeshs-cashless-economy} (Accessed: 2026-12-06)}
}

@article{KumarCSCW,
author = {Kumar, Neha and Jafarinaimi, Nassim and Bin Morshed, Mehrab},
title = {Uber in Bangladesh: The Tangled Web of Mobility and Justice},
year = {2018},
issue_date = {November 2018},
publisher = {Association for Computing Machinery},
address = {New York, NY, USA},
volume = {2},
number = {CSCW},
url = {https://doi.org/10.1145/3274367},
doi = {10.1145/3274367},
journal = {Proc. ACM Hum.-Comput. Interact.},
month = nov,
articleno = {98},
numpages = {21}
}

@article{HaqueUber,
author = {Haque, S. M. Taiabul and Rashed, Rayhan and Bin Morshed, Mehrab and Rony, Md Main Uddin and Hassan, Naeemul and Ahmed, Syed Ishtiaque},
title = {Exploring the Tensions between the Owners and the Drivers of Uber Cars in Urban Bangladesh},
year = {2021},
issue_date = {April 2021},
publisher = {Association for Computing Machinery},
address = {New York, NY, USA},
volume = {5},
number = {CSCW1},
url = {https://doi.org/10.1145/3449244},
doi = {10.1145/3449244},
journal = {Proc. ACM Hum.-Comput. Interact.},
month = apr,
articleno = {170},
numpages = {25}
}

@String{Computing = "Computing" }

@String{Springer = "Springer-Verlag" }

\appendix

\section{Appendix}

\subsection{Positionality}
Our team consists of two software engineers who worked on this as independent researchers under the supervision of a faculty member with expertise in HCI. We all live in Dhaka, Bangladesh, and Bangla is our first language. Although none of us have experience working as ride-sharing drivers, we regularly use Uber, Pathao, and inDrive as passengers and have often observed the challenges drivers face. This familiarity helped us connect with drivers, communicate with them, and understand the perspective they tried to describe.

Two of us conducted the interviews, one woman and one man, while all participants were men. The interviewer's gender might have influenced what drivers chose to share. Furthermore, since we are not drivers, we might have been perceived as part of the group that rates them, which could have made some drivers more careful in what they said.

As software engineers, we may be predisposed to interpret problems as interface design issues rather than outcomes of fares, commissions, or regulatory factors. As passengers, we may also subconsciously prioritize solutions that benefit riders, even when addressing driver-specific issues. To mitigate these biases, we asked drivers what changes they would implement and sought to understand the rationale behind their choices, including perspectives that did not align with our initial framing, such as drivers who considered the platforms fair or did not feel entitled to request more. Finally, because we do not rely on these platforms for our income, unlike most participants, our understanding of the pressures they experience may be limited.

\subsection{Interview Protocol}
\label{subsec:interview-protocol}
\textbf{Experience with Ride-Share Apps}
\begin{enumerate}
    \item How frequently do trip dispatch pop-ups appear while you are actively navigating complex traffic, making turns, or traveling at highway speeds?
    \item Do countdown bars or animated maps draw your eyes away from the road?
    \item Do timers or alerts affect your hand stability while driving?
    \item How often do you accept or decline an offer just to remove it from the screen for driving safety?
    \item How is your stress level affected when multiple offers are rapidly shown?
    \item How do offer alert sounds affect your stress and focus while driving?
    \item How does the density of information on the trip offer cards affect your stress level? 
    \item When running multiple ride-share platforms simultaneously, how do you physically handle concurrent alert notifications?
    \item Does any offer card require scrolling or multi-step tapping?
    \begin{itemize}
        \item Which apps require multi-step tapping? How does multi-step tapping impact your primary vehicle control?
    \end{itemize}
\end{enumerate}

\textbf{Understanding App UI Preferences}
\begin{enumerate}[resume]
    \item What are the absolute minimum data fields required for a decision?
    \begin{itemize}
        \item If you could reorder or resize screen elements on the offer card, which single parameter would you make most prominent?
    \end{itemize}
    \item Which app do you think handles the offering mechanism better?
    \begin{itemize}
        \item What features make you like their approach?
        \item Which layout do you like the most visually?
    \end{itemize}
    \item Would you still prefer one-tap acceptance if it sometimes led you to accept trips that do not pay well?
    \begin{itemize}
        \item Would you prefer a screen with one extra confirmation step if it showed the full pay details?
    \end{itemize}
\end{enumerate}

\textbf{ Analyzing Trip Offer Design in Ride-Share Applications}
\begin{enumerate}[resume]
    \item Have you experienced discrepancies between different devices?
    \item How often do you accidentally accept a trip?
    \item Is any of the following information on an offer ever different from how the trip turns out?
    \begin{itemize}
        \item What do you do when this happens?
        \item How much faith do you have that the fare shown on the dispatch pop-up will match the final payout after trip completion?
    \end{itemize}
    \item Have you ever lost earnings due to app glitches, technical difficulties, or sudden algorithmic/rate changes?
    \begin{itemize}
        \item How often does the app respond slowly, so that a second tap does something you did not intend?
    \end{itemize}
    \item How would you describe the physical size, placement, and visual contrast of the "Accept" versus "Decline" buttons on dispatch offer cards?
    \item To what degree do you agree/disagree with this statement: "Declining a trip is harder compared to accepting one on my offer screen"
    \begin{itemize}
        \item What happens, if anything, when your trip acceptance rate drops below a threshold?
    \end{itemize}
    \item When there are vouchers or discounts associated with a trip, are you able to see whether a discount is being applied?
    \begin{itemize}
        \item If yes: Does the app show the fare before or after the discount is applied?
        \item If not: Would you like the option to see it?
        \item Would you prefer the fare to be shown with the discount applied or without it?
        \item Have you ever had issues with trips where discounts were applied?
        \item If yes: What sort of issues did you encounter?
    \end{itemize}
    \item Can you tell from an offer whether the trip will cover your operating costs? Why or why not?
    \item How often does a trip end up paying less than you expected when you accepted it?
\end{enumerate}

\textbf{Exploring Driver Perceptions of Trip Requests}
\begin{enumerate}[resume]
    \item How do you perceive the loudness, vibration intensity, and pitch of incoming dispatch notifications while operating the vehicle?
    \item When multiple trip parameters are displayed simultaneously under a fixed timer, which single metric do you focus on/triage first?
    \item When the drop-off location on an offer is not clear, how do you decide whether to accept?
    \begin{itemize}
        \item Do you rely more on the visual map route preview or the numerical distance text when evaluating an offer in a few seconds?
        \item What specific mental shortcuts or rules of thumb do you rely on when offer details are incomplete?
    \end{itemize}
    \item To your knowledge, does touching your phone to respond to an offer conflict with any traffic law?
    \begin{itemize}
        \item Have you ever gotten into legal trouble because you interacted with your phone and lost focus while driving?
    \end{itemize}
    \item Overall, how fair or unfair do you feel is the way offers are given to drivers?
    \item Do you think ride-sharing companies listen to driver feedback?
    \begin{itemize}
        \item Have you ever provided feedback?
        \item Have they made any changes you appreciate?
    \end{itemize}
    \item What do you think about auto-accept features?
    \item Of the apps you have used, which do you prefer the most?
    \begin{itemize}
        \item Why do you prefer this application?
        \item How would you rate each app you use based on how easy, clean, and modern the interface is overall, regardless of the financial earnings it delivers?
    \end{itemize}
    \item In your opinion, when is it better to show offer requests instead of during a trip?
    \item Which features do you think will make the offer mechanism better?
\end{enumerate}

\subsection{Raw NASA-TLX Questionnaire}\label{subsec:nasa-tlx}
\begin{table}[!htb]
  \caption{Adapted Raw NASA-TLX questionnaire}
  \label{tab:nasa-tlx-ques}
  \begin{tabular*}{\textwidth}{@{\extracolsep{\fill}}c p{0.68\textwidth} l@{}}
    \toprule
    \textbf{\#} & \textbf{Question} & \textbf{Dimension} \\
    \midrule
    1 & \raggedright How mentally demanding is it to evaluate a trip request while driving? & Mental Demand \\
    2 & \raggedright How much physical effort does it take to respond to offer pop-ups over a full shift? & Physical Demand \\
    3 & \raggedright How hurried or rushed do you feel by dispatch countdown timers when deciding to accept or decline? & Temporal Demand \\
    4 & \raggedright How successful do you feel you are at accepting only high-value/optimal trips under current dispatch timing constraints? & Performance\textsuperscript{*} \\
    5 & \raggedright How hard do you have to work mentally and physically to evaluate and process dispatch card metrics before the timer expires? & Effort \\
    6 & \raggedright How frustrated do you feel when dispatch alerts arrive when you are changing lanes or navigating complex traffic? & Frustration \\
    \bottomrule
    \multicolumn{3}{l}{\footnotesize \textsuperscript{*}Indicates reverse-scored item.}
  \end{tabular*}
\end{table}

\clearpage

\subsection{Offer Screen Element Mapping}
\begin{table}[!h]
\centering
\scriptsize
\caption[Offer-screen element walkthrough, dark pattern strategy, and attribute mapping]{Offer-screen elements across Uber, Pathao and inDrive (23 screens), mapped to walkthrough aspects~\cite{light2018walkthrough}, dark-pattern strategies~\cite{Gray10.1145/3613904.3642436} and attributes~\cite{Mathur10.1145/3411764}.}
\label{tab:offer-screen-mapping}
\begin{tabular*}{\linewidth}{@{}p{0.05 \textwidth} p{0.12\textwidth} p{0.15\textwidth} p{0.15\textwidth} p{0.10\textwidth}  p{0.15\textwidth} p{0.10\textwidth} @{}}
\toprule
\textbf{Screen element} &  \textbf{Uber (7 offers)} & \textbf{Pathao (5 offers, 4 in-trip, 3 receipts)} & \textbf{inDrive (1 list, 3 requests)} & \textbf{Walkthrough aspect} & \textbf{Strategy} & \textbf{Attribute}   \\
\midrule
Accept option &	Full-width colored button labeled "Accept" ("Match" in 2 of 7); the countdown meter depletes in the button &	Full-width green button "Accept ride request"; countdown circle inside it; car bidding screen shows "Accept" beside "Counter offer" & Full-width lime button "Accept for BDT…" &	User interface arrangement; symbolic representation	& Interface Interference $\rightarrow$ Manipulating Visual Choice Architecture $\rightarrow$ Visual Prominence / False Hierarchy &	Asymmetric \\ \midrule

Decline option    & Small unlabeled ``X'' in a corner (7 of 7)                                                       & Small ``X'' (2 offers) or ``Skip'' (1); none visible on the car bidding screen; partly covered on 1 & Full-width grey "Close" below the counter-offers (2 of 3 requests; cut off in 1) & User interface arrangement; symbolic representation & Interface Interference $\rightarrow$ Visual Prominence / False Hierarchy; Obstruction where no decline option is visible & Asymmetric                  \\ \midrule
Decline wording   & No ``Decline'' label                                                                              & No ``Decline'' label (``Skip'' on 1)                                                                & No ``Decline'' label                                                     & Textual content and tone                            & Interface Interference                                                                                                   & Asymmetric                   \\ \midrule
Timer             & Shown as the accept button meter depleting                                                           & Seconds remaining in a circle                    & None visible                                                                     & Functions and features                              & Social Engineering $\rightarrow$ Urgency $\rightarrow$ Countdown Timer                                                   & None                            \\ \midrule
Locations         & Pickup only as ``Dhaka Division'' with or without a postcode (5 of 7); drop-off the same (4 of 7) & Full addresses in English and Bangla                                                            & Short place names, sometimes without an area                                     & Functions and features                              & Hiding Information                                                                                                       & Information hiding           \\ \midrule
Distance and time & Pickup and trip distance and minutes (7 of 7); fare per km (5 of 7)                             & One ``Distance'' figure on motorbike offers; pickup distance only on the car screen               & Approximate pickup distance; trip distance and time only on the map              & Functions and features                              & Hiding Information                                                                                                       & Information hiding (partial) \\ \midrule
Payment method    & ``Cash payment'' label (7 of 7)                                                                   & Not shown                                                                                       & Not shown                                                                        & Functions and features                              & Hiding Information                                                                                                       & Information hiding           \\ \midrule
Discount          & Not shown on offers                                                                             & Not shown on offers or in-trip screens (0 of 9); shown only on receipts (3 of 3)                & Not shown on offers                                                              & Functions and features                              & Sneaking $\rightarrow$ Hiding Information $\rightarrow$ Drip Pricing / Hidden Costs                                      & Information hiding           \\ \midrule
Rider information & Rating only                                                                                     & Name and rating                                                                                 & Name, rating with number of ratings, sometimes a photo                           & Functions and features                              & Not a dark pattern                                                                                                       & None                             \\
            \bottomrule
\end{tabular*}
\end{table}

\clearpage

\subsection{Codebook}
\begin{table}[!htb]
  \caption{Codebook from analysis of responses}
  \label{tab:codebook-themes}
  \scriptsize
  \begin{tabular*}{\textwidth}{@{\extracolsep{\fill}}p{0.10\textwidth} p{0.15\textwidth} p{0.30\textwidth} p{0.38\textwidth}@{}}
    \toprule
    \textbf{Theme} & \textbf{Code} & \textbf{Description} & \textbf{Example Quote} \\
    \midrule
    \multirow{3}{0.10\textwidth}{\raggedright \textbf{Offer card temporal pressure}} & Timer too short & The countdown leaves too little time to read and judge an offer, so drivers want longer timers. & "Since time is short and location is also sometimes obscure, we barely have the time to zoom into the map to understand the locations." (P20) \\
        & Competing for shared requests & Participants said the same request goes to several drivers, so any delay means losing the trip to another driver. & "Gradually it is becoming very competitive. One request goes to multiple drivers so I have to constantly be alert and keep an eye out." (P17) \\
        & Accepting first, checking later & Drivers accept before reading the details, then check and cancel if unsuitable, which hurts their cancellation record. & "In case of exclusive trip requests multi-tap is not an issue but for non-exclusive requests we accept it without reading any info." (P18) \\
    \midrule
    \multirow{5}{0.10\textwidth}{\raggedright \textbf{Trip information obscurity}} & Vague location & Locations are shown only as a postcode or large area, so the exact spot is unknown to drivers. & "The location is sometimes vague, showing only the city and code name. It makes it hard for us to pinpoint the location because the city area is huge." (P3) \\
        & Inaccurate map and routes & Wrong distances, outdated routes and maps that are hard to read for drivers. & "Maps often show the wrong path. When a passenger is just in the next alley, the map shows a very complicated route that is unnecessary" (P12) \\
        & Trip changes not shown & Participants cannot see additional stops or mid-trip destination changes. & "Additional stops are not shown in the offer card. For example, there is a straightforward way to go to a place from pickup. But the passenger has a stop elsewhere which I could not see and so needed to take a route with more traffic." (P20) \\
        & Passenger information & Participants want passengers' photo, gender, verification, profile, or reachable contact, for safety and to find riders reliably. & "A user photo should be added. A lot of new users do not understand and cannot find us. With more user info it would be easier for us to find them" (P11) \\
        & Safety concerns about unknown areas & Vague destinations raise fears of unsafe areas, especially at night, among drivers. Some trips into avoided areas are accepted unknowingly. & "If it's night and the destination could be in a sketchy area I feel worried about my safety. I try to cancel that ride even if it's well-paying after accepting" (P8) \\
        \midrule
    \multirow{3}{0.10\textwidth}{\raggedright \textbf{App usage while driving}} & Attention pulled off the road & Offers take drivers' eyes off driving, lower concentration or feel risky. Participants sometimes missed offers in traffic. & "I feel disappointed for missing a profitable offer due to being in a critical traffic situation and unable to move my hands." (P2) \\
        & Stress depends on context & Stress from offers varies with road conditions and how familiar the area is to a driver. & "The mental stress from constant notifications from the app heavily depends on the road condition" (P13) \\
        & Traffic law and police & Phone use, parking and police checks related to handling offers. Participants reveal there are legal differences between countries. & "In Australia, ride-share drivers can legally touch their phone for a few seconds while driving to accept a trip. In case they are charged for checking their phone, they need to prove that they were checking trip requests." (P13) \\
        \midrule
    \multirow{3}{0.10\textwidth}{\raggedright \textbf{Coping Strategies on the move}} & Pulling over or slowing down to read & Drivers stop at the roadside or slow down to read an offer safely. & "When a offer is incoming, I slow down my CNG and go to a side of the ride to check all the information." (P5) \\
        & Checking only when idle / switching requests off & Drivers look at offers only when stationary, never use the phone while driving, or turn requests off. & "Uber has the option to turn off trip requests. I turn it off when I am feeling super frustrated" (P17) \\
        & Literacy limits reading the card & Drivers with limited literacy read only the fare and want icons instead of text. & "It doesn’t matter what info is shown in an offer because I can’t read. I finalize a trip only after speaking with the passenger over phone." (P1) \\
        \midrule
    \multirow{3}{0.10\textwidth}{\raggedright \textbf{Trip judgment under uncertainty}} & Rules of thumb & Participants consider quick heuristics: distance vs fare, value of time, traffic, fuel price, whether the trip heads home. & "I reject requests when the passenger’s destination does not match my intended destination, such as the office." (P11) \\
        & Calling the rider to confirm & Drivers call the rider to find out the exact location before deciding, at their own cost. & "Sometimes the post code number is not correct and I have to call the passenger to confirm" (P17) \\
        & Experience and local knowledge & Long-time drivers rely on experience, or on knowledge of postcodes and areas, to judge offers. Handling offers gets easier with experience and beginners struggle more. & "Checking offers while driving felt more challenging as a beginner but as I gained experience it became easier." (P5) \\
        \midrule
    \multirow{3}{0.10\textwidth}{\raggedright \textbf{Absence of cash amount}} & Discount hidden or revealed after the trip & Drivers cannot see a rider discount or its amount when accepting and find out at the end. & "I faced this just 2 hours ago. I saw 1100tk as my fare but received only 900 after the trip. This created confusion and frustration for me" (P18) \\
        & Cash shortage, wallet and withdrawal problems & To many participants, discounts mean less cash. The digital payment goes to a wallet with delays, limits or confusing digital payment. & "It would have been better if there an option to take out that money whenever we wanted instead of waiting for an uncertain time." (P2) \\
        & Unpredictable earnings & Hidden amounts make daily earnings hard to predict and targets hard to reach for drivers. & "If I get too many discounted rides then I can barely break even with my earnings that day" (P7) \\
        \midrule
    \multirow{2}{0.10\textwidth}{\raggedright \textbf{Steering toward acceptance}} & Unequal accept and decline buttons	& Participants report "Accept" is bigger, brighter or labelled while "Decline" is small, low-contrast or absent. & "Buttons don't have enough contrast. Accept should be green and reject should be red." (P18) \\
        & No easy way to decline & Participants reported the absence of a reject option, waiting out the timer, giving a reason, or extra steps to decline or cancel. & "Uber shows a cross to reject a trip, but Pathao doesn't have any option to reject at all. I need to wait the entire 30s" (P19) \\
        \bottomrule
  \end{tabular*}
\end{table}

\begin{table}[!htb]
  \label{tab:codebook-themes-p2}
  \scriptsize
  \begin{tabular*}{\textwidth}{@{\extracolsep{\fill}}p{0.10\textwidth} p{0.15\textwidth} p{0.30\textwidth} p{0.38\textwidth}@{}}
    \toprule
    \textbf{Theme} & \textbf{Code} & \textbf{Description} & \textbf{Example Quote} \\
    \midrule
    \multirow{2}{0.10\textwidth}{\raggedright \textbf{Fare strategy confusion}} & Hidden fees, commission and low fares & Commissions, 'safety coverage' fees and falling fares cut drivers' income. & "Previously fare was fair and had waiting fee but now it has become very unprofitable due to price hike but unchanged profit" (P20) \\
        & Bidding pressure & Bidding gives passengers power over pay and forces haggling.  Drivers want standardized fares. & "I don’t like the bidding system at all; I think it’s more detrimental. If apps can ensure a justified, standard fare then bidding should not be needed." (P19) \\
        \midrule
    \multirow{3}{0.10\textwidth}{\raggedright \textbf{Penalties and powerlessness}} & Suspension or bans & Drivers' accounts are temporarily banned or suspended, often without a chance to respond. & "If I cancel too much, they temporarily ban my account." (P14) \\
        & No way to check or correct & Drivers feel they have no way to verify or fix misleading information. & "I don't really have anything to do. Usually passengers need to get off a little further than the location they picked. I just go to their desired place as it would be rude to drop them off in the middle of a road" (P1) \\
        & Platforms don't listen and side with passengers &	Feedback ignored, complaints stalled, passengers' complaints acted on faster than drivers'. & "If a customer provides a negative review and drivers try to justify what happened, they do not ever listen to the drivers." (P14) \\
        \midrule
    \multirow{4}{0.10\textwidth}{\raggedright \textbf{Suggestions for improvement}} & Fields drivers prioritize &	Fields drivers look at first or consider most important (fare, distance, drop-off, cost per km). & "Pickup location is significant because if the distance is too much, the passengers might usually cancel and take another ride." (P14) \\
        & Requested features & Participant requests: fare and discount breakdown, clearer locations, passenger photo, saved routes, bonuses, voice support. & "All the apps are more or less okay, but they should maintain at least the previously mentioned four parameters for driver transparency." (P13) \\
        & Alert sounds: helpful vs annoying & Loud alerts help some participants in noisy traffic but annoy others. Drivers want volume control. & "I do not find the notification sound annoying, in fact while driving in a very noisy area it helps us to realize that an offer has come. I wish I could control the volume." (P18) \\
        & Timing of new offers & Whether offers should appear during a trip, near its end, or only after it ends or with consent. & "New trip requests must not be shown during a ride. Only navigation notifications could be allowed but other ones must be shown after the ride ends" (P10) \\
        \bottomrule
    \end{tabular*}
\end{table}

\end{document}